\documentclass[11pt]{article}
\usepackage[T1]{fontenc}
\usepackage[bf,small]{caption}
\usepackage[export]{adjustbox}
\usepackage[sort&compress,square,numbers]{natbib}
\usepackage[title]{appendix}
\usepackage{amsmath,amsthm,amssymb,setspace,enumitem,titlesec,verbatim,color,array,multirow,comment,graphicx}
\usepackage{mathtools}
\providecommand*\coloneqq{\vcentcolon\mathrel{\mkern-1.2mu}=}
\usepackage{authblk}
\usepackage{bbm}
\usepackage{fullpage}
\usepackage{graphbox}
\usepackage{xcolor}
\usepackage{booktabs}
\usepackage{hyperref}
\hypersetup{hidelinks}
\usepackage[capitalize]{cleveref}

\usepackage{multicol}
\usepackage{subcaption}
\usepackage{times}
\usepackage{nicefrac}

\usepackage[top=2.5cm,left=2.7cm,right=2.7cm,bottom=3.2cm]{geometry}

\let\leq=\leqslant
\let\geq=\geqslant

\newcommand{\fix}{\rho}
\newcommand{\dB}{\mathrm{dB}}
\newcommand{\Bd}{\mathrm{Bd}}

\makeatletter
\newcommand{\ledger}[1]{\ifcsname ledger@#1\endcsname\csname ledger@#1\endcsname\else\errmessage{undefined ledger number #1}\fi}
\expandafter\newcommand\csname ledger@B6-minN-hub\endcsname{6}
\expandafter\newcommand\csname ledger@B6-minbc-hub\endcsname{115.8}
\expandafter\newcommand\csname ledger@B6-minN-leafhead\endcsname{5}
\expandafter\newcommand\csname ledger@B6-minbc-leafhead\endcsname{529.7}
\expandafter\newcommand\csname ledger@B6-minN-uniform\endcsname{7}
\expandafter\newcommand\csname ledger@B6-minbc-uniform\endcsname{2777.7}
\expandafter\newcommand\csname ledger@B6-minN-leaf\endcsname{9}
\expandafter\newcommand\csname ledger@B6-minbc-leaf\endcsname{195.5}
\expandafter\newcommand\csname ledger@B7-at-t1-N50\endcsname{10.9070}
\expandafter\newcommand\csname ledger@B7-at-t1-N100\endcsname{10.4195}
\expandafter\newcommand\csname ledger@B7-at-t1-N1000\endcsname{10.0393}
\expandafter\newcommand\csname ledger@B7-at-t1-N10000\endcsname{10.0039}
\expandafter\newcommand\csname ledger@B8-window-lo-r10.5\endcsname{0.610}
\expandafter\newcommand\csname ledger@B8-window-hi-r10.5\endcsname{1.640}
\expandafter\newcommand\csname ledger@B8-window-lo-r12\endcsname{0.382}
\expandafter\newcommand\csname ledger@B8-window-hi-r12\endcsname{2.618}
\expandafter\newcommand\csname ledger@B8-window-lo-r20\endcsname{0.146}
\expandafter\newcommand\csname ledger@B8-window-hi-r20\endcsname{6.854}
\expandafter\newcommand\csname ledger@B10-N200-bc20-lo\endcsname{0.96847}
\expandafter\newcommand\csname ledger@B10-N200-bc20-hi\endcsname{0.99925}
\expandafter\newcommand\csname ledger@C2-maxK1\endcsname{1.022}
\expandafter\newcommand\csname ledger@C2-maxK2\endcsname{1.036}
\expandafter\newcommand\csname ledger@C4-maxpi-random\endcsname{50.4}
\expandafter\newcommand\csname ledger@C4-argmax-random\endcsname{100$, $\delta = 0.99$ and $b/c = 50}
\expandafter\newcommand\csname ledger@C4-maxpi-birth\endcsname{50.1}
\expandafter\newcommand\csname ledger@C5-inside\endcsname{19/20}
\expandafter\newcommand\csname ledger@C5-maxz\endcsname{2.28}
\expandafter\newcommand\csname ledger@E-cond\endcsname{8.2\times 10^{5}}
\expandafter\newcommand\csname ledger@E-solver-agreement\endcsname{7.9\times 10^{-13}}
\expandafter\newcommand\csname ledger@G-BA1-N100-lo\endcsname{1.79}
\expandafter\newcommand\csname ledger@G-BA1-N100-hi\endcsname{2.09}
\expandafter\newcommand\csname ledger@G-BA1-N1000\endcsname{1.81}
\expandafter\newcommand\csname ledger@G-BA2-N100-lo\endcsname{4.75}
\expandafter\newcommand\csname ledger@G-BA2-N100-hi\endcsname{5.02}
\expandafter\newcommand\csname ledger@G-BA2-N1000\endcsname{4.75}
\expandafter\newcommand\csname ledger@G-BA3-N100-lo\endcsname{8.03}
\expandafter\newcommand\csname ledger@G-BA3-N100-hi\endcsname{8.47}
\expandafter\newcommand\csname ledger@G-BA3-N1000\endcsname{7.50}
\expandafter\newcommand\csname ledger@G-config-lo\endcsname{1.67}
\expandafter\newcommand\csname ledger@G-config-hi\endcsname{3.74}
\expandafter\newcommand\csname ledger@G-twostars-L0\endcsname{1.12}
\expandafter\newcommand\csname ledger@G-twostars-L20\endcsname{1.33}
\expandafter\newcommand\csname ledger@G-community-count\endcsname{23}
\expandafter\newcommand\csname ledger@G-starplus1-dB\endcsname{2.73}
\expandafter\newcommand\csname ledger@G-star-best\endcsname{10.42}
\expandafter\newcommand\csname ledger@G-K2-N100\endcsname{461}
\expandafter\newcommand\csname ledger@G-K2-N400\endcsname{1654}
\expandafter\newcommand\csname ledger@G-K2-per-N\endcsname{4.1}
\expandafter\newcommand\csname ledger@G-census-N8\endcsname{11{,}117}
\expandafter\newcommand\csname ledger@G-census-N8-dBfails\endcsname{4{,}497}
\expandafter\newcommand\csname ledger@G-census-trees\endcsname{13{,}140}
\expandafter\newcommand\csname ledger@G-sample20\endcsname{2000}
\expandafter\newcommand\csname ledger@G-sample20-star\endcsname{13}
\expandafter\newcommand\csname ledger@GM-hub-PD-N100\endcsname{2.18}
\expandafter\newcommand\csname ledger@GM-hub-PD-Ninf\endcsname{2.40}
\expandafter\newcommand\csname ledger@GM-hub-SD-N100\endcsname{7.69}
\expandafter\newcommand\csname ledger@GM-hub-SD-Ninf\endcsname{6.98}
\expandafter\newcommand\csname ledger@GM-hub-SH-N100\endcsname{1.82}
\expandafter\newcommand\csname ledger@GM-hub-SH-Ninf\endcsname{1.98}
\expandafter\newcommand\csname ledger@GM-random-PD-N100\endcsname{1.18}
\expandafter\newcommand\csname ledger@GM-random-PD-Ninf\endcsname{1.35}
\expandafter\newcommand\csname ledger@GM-random-SD-N100\endcsname{12.1}
\expandafter\newcommand\csname ledger@GM-random-SD-Ninf\endcsname{12.9}
\expandafter\newcommand\csname ledger@GM-random-SH-N100\endcsname{8.09}
\expandafter\newcommand\csname ledger@GM-random-SH-Ninf\endcsname{8.38}
\expandafter\newcommand\csname ledger@GM-check-adjoint\endcsname{4.7\times 10^{-12}}
\expandafter\newcommand\csname ledger@GM-check-fd\endcsname{2.5\times 10^{-6}}
\expandafter\newcommand\csname ledger@GM-graphs-count\endcsname{11}
\expandafter\newcommand\csname ledger@GM-tail-SD-N30\endcsname{1.83}
\expandafter\newcommand\csname ledger@GM-tail-SD-N100\endcsname{0.48}
\expandafter\newcommand\csname ledger@BL-sporadic\endcsname{8}
\expandafter\newcommand\csname ledger@BL-sporadic-N6\endcsname{1}
\expandafter\newcommand\csname ledger@BL-sporadic-N8\endcsname{7}
\expandafter\newcommand\csname ledger@BL-graphs\endcsname{12{,}111}
\expandafter\newcommand\csname ledger@BL-trees\endcsname{939}
\expandafter\newcommand\csname ledger@DS-star-Db-hub\endcsname{3.15}
\expandafter\newcommand\csname ledger@DS-star-Db-random\endcsname{3.21}
\expandafter\newcommand\csname ledger@PG-graphs\endcsname{13}
\expandafter\newcommand\csname ledger@PG-star-dB\endcsname{4}
\expandafter\newcommand\csname ledger@PG-star-Bd-group\endcsname{2.06}
\expandafter\newcommand\csname ledger@PG-star-Db-group\endcsname{1.56}
\expandafter\newcommand\csname ledger@PG-star-Bd-indiv\endcsname{2.69}
\expandafter\newcommand\csname ledger@PG-star-Db-indiv\endcsname{0.23}
\expandafter\newcommand\csname ledger@PG-doublestar-dB-indiv\endcsname{0.35}
\expandafter\newcommand\csname ledger@PG-hub-breakeven\endcsname{2.02}
\expandafter\newcommand\csname ledger@PG-leaf-breakeven\endcsname{3.92}
\expandafter\newcommand\csname ledger@PG-lower-group-N8\endcsname{862}
\expandafter\newcommand\csname ledger@PG-median-group-N8\endcsname{0.78}
\expandafter\newcommand\csname ledger@PG-max-group-N8\endcsname{11.6}
\expandafter\newcommand\csname ledger@PG-lower-group-N20\endcsname{9}
\expandafter\newcommand\csname ledger@PG-median-group-N20\endcsname{0.16}
\expandafter\newcommand\csname ledger@PG-max-group-N20\endcsname{0.3}
\expandafter\newcommand\csname ledger@PG-lower-indiv-N8\endcsname{1{,}451}
\expandafter\newcommand\csname ledger@PG-median-indiv-N8\endcsname{0.98}
\expandafter\newcommand\csname ledger@PG-max-indiv-N8\endcsname{16.8}
\expandafter\newcommand\csname ledger@PG-lower-indiv-N20\endcsname{19}
\expandafter\newcommand\csname ledger@PG-median-indiv-N20\endcsname{0.07}
\expandafter\newcommand\csname ledger@PG-max-indiv-N20\endcsname{1.3}
\makeatother

\makeatletter
\newcommand{\closedform}[1]{\ifcsname cf@#1\endcsname\csname cf@#1\endcsname\else\errmessage{undefined closed form #1}\fi}
\expandafter\newcommand\csname cf@slope-C-center\endcsname{\frac{- 2 b \delta^{2} n^{4} + 4 b \delta^{2} n^{3} - 2 b \delta^{2} n^{2} + 3 b \delta n^{4} - 4 b \delta n^{3} + 5 b \delta n^{2} - b n^{4} - 3 b n^{2} - c \delta^{3} n^{5} + 5 c \delta^{3} n^{4} - 10 c \delta^{3} n^{3} + 10 c \delta^{3} n^{2} - 5 c \delta^{3} n + c \delta^{3} + c \delta^{2} n^{5} - 6 c \delta^{2} n^{4} + 12 c \delta^{2} n^{3} - 12 c \delta^{2} n^{2} + 7 c \delta^{2} n - 2 c \delta^{2} + c \delta n^{5} + 3 c \delta n^{4} - 3 c \delta n^{3} + 4 c \delta n^{2} - 2 c \delta n + c \delta - c n^{5} - 2 c n^{4} - c n^{3}}{2 \left(\delta^{2} n^{5} - 3 \delta^{2} n^{4} + 2 \delta^{2} n^{3} + 2 \delta^{2} n^{2} - 3 \delta^{2} n + \delta^{2} - 2 \delta n^{5} + 2 \delta n^{4} + 2 \delta n - 2 \delta + n^{5} + n^{4} + 2 n^{3} + 2 n^{2} + n + 1\right)}}
\expandafter\newcommand\csname cf@slope-C-leaf\endcsname{\frac{2 b \delta^{3} n^{6} - 10 b \delta^{3} n^{5} + 18 b \delta^{3} n^{4} - 14 b \delta^{3} n^{3} + 4 b \delta^{3} n^{2} - 5 b \delta^{2} n^{6} + 21 b \delta^{2} n^{5} - 33 b \delta^{2} n^{4} + 27 b \delta^{2} n^{3} - 10 b \delta^{2} n^{2} + 4 b \delta n^{6} - 13 b \delta n^{5} + 20 b \delta n^{4} - 15 b \delta n^{3} + 8 b \delta n^{2} - b n^{6} + 2 b n^{5} - 5 b n^{4} + 2 b n^{3} - 2 b n^{2} + c \delta^{4} n^{7} - 8 c \delta^{4} n^{6} + 27 c \delta^{4} n^{5} - 50 c \delta^{4} n^{4} + 55 c \delta^{4} n^{3} - 36 c \delta^{4} n^{2} + 13 c \delta^{4} n - 2 c \delta^{4} - 2 c \delta^{3} n^{7} + 14 c \delta^{3} n^{6} - 44 c \delta^{3} n^{5} + 80 c \delta^{3} n^{4} - 92 c \delta^{3} n^{3} + 68 c \delta^{3} n^{2} - 30 c \delta^{3} n + 6 c \delta^{3} - 4 c \delta^{2} n^{6} + 20 c \delta^{2} n^{5} - 43 c \delta^{2} n^{4} + 55 c \delta^{2} n^{3} - 43 c \delta^{2} n^{2} + 21 c \delta^{2} n - 6 c \delta^{2} + 2 c \delta n^{7} - 2 c \delta n^{6} - 2 c \delta n^{5} + 7 c \delta n^{4} - 12 c \delta n^{3} + 13 c \delta n^{2} - 4 c \delta n + 2 c \delta - c n^{7} - c n^{5} - 2 c n^{2}}{2 n \left(\delta^{3} n^{6} - 4 \delta^{3} n^{5} + 5 \delta^{3} n^{4} - 5 \delta^{3} n^{2} + 4 \delta^{3} n - \delta^{3} - 2 \delta^{2} n^{6} + 5 \delta^{2} n^{5} - 5 \delta^{2} n^{4} + 2 \delta^{2} n^{3} + 4 \delta^{2} n^{2} - 7 \delta^{2} n + 3 \delta^{2} + \delta n^{6} - 2 \delta n^{5} + 3 \delta n^{4} - \delta n^{2} + 2 \delta n - 3 \delta + n^{5} + n^{4} + 2 n^{3} + 2 n^{2} + n + 1\right)}}
\expandafter\newcommand\csname cf@slope-D-center\endcsname{\frac{2 b \delta^{2} n^{4} - 4 b \delta^{2} n^{3} + 2 b \delta^{2} n^{2} - 5 b \delta n^{4} + 4 b \delta n^{3} - 3 b \delta n^{2} + 3 b n^{4} + b n^{2} + c \delta^{3} n^{5} - 5 c \delta^{3} n^{4} + 10 c \delta^{3} n^{3} - 10 c \delta^{3} n^{2} + 5 c \delta^{3} n - c \delta^{3} - c \delta^{2} n^{5} + 6 c \delta^{2} n^{4} - 12 c \delta^{2} n^{3} + 12 c \delta^{2} n^{2} - 7 c \delta^{2} n + 2 c \delta^{2} - c \delta n^{5} - c \delta n^{4} + 3 c \delta n^{3} - 6 c \delta n^{2} + 2 c \delta n - c \delta + c n^{5} + c n^{3} + 2 c n^{2}}{2 \left(\delta^{2} n^{5} - 3 \delta^{2} n^{4} + 2 \delta^{2} n^{3} + 2 \delta^{2} n^{2} - 3 \delta^{2} n + \delta^{2} - 2 \delta n^{5} + 2 \delta n^{4} + 2 \delta n - 2 \delta + n^{5} + n^{4} + 2 n^{3} + 2 n^{2} + n + 1\right)}}
\expandafter\newcommand\csname cf@slope-D-leaf\endcsname{\frac{- 2 b \delta^{3} n^{6} + 10 b \delta^{3} n^{5} - 18 b \delta^{3} n^{4} + 14 b \delta^{3} n^{3} - 4 b \delta^{3} n^{2} + 5 b \delta^{2} n^{6} - 19 b \delta^{2} n^{5} + 31 b \delta^{2} n^{4} - 29 b \delta^{2} n^{3} + 12 b \delta^{2} n^{2} - 4 b \delta n^{6} + 11 b \delta n^{5} - 16 b \delta n^{4} + 17 b \delta n^{3} - 12 b \delta n^{2} + b n^{6} - 2 b n^{5} + 3 b n^{4} - 2 b n^{3} + 4 b n^{2} - c \delta^{4} n^{7} + 8 c \delta^{4} n^{6} - 27 c \delta^{4} n^{5} + 50 c \delta^{4} n^{4} - 55 c \delta^{4} n^{3} + 36 c \delta^{4} n^{2} - 13 c \delta^{4} n + 2 c \delta^{4} + 2 c \delta^{3} n^{7} - 14 c \delta^{3} n^{6} + 44 c \delta^{3} n^{5} - 80 c \delta^{3} n^{4} + 92 c \delta^{3} n^{3} - 68 c \delta^{3} n^{2} + 30 c \delta^{3} n - 6 c \delta^{3} + 4 c \delta^{2} n^{6} - 22 c \delta^{2} n^{5} + 45 c \delta^{2} n^{4} - 53 c \delta^{2} n^{3} + 41 c \delta^{2} n^{2} - 21 c \delta^{2} n + 6 c \delta^{2} - 2 c \delta n^{7} + 2 c \delta n^{6} + 4 c \delta n^{5} - 11 c \delta n^{4} + 10 c \delta n^{3} - 9 c \delta n^{2} + 4 c \delta n - 2 c \delta + c n^{7} + c n^{5} + 2 c n^{4}}{2 n \left(\delta^{3} n^{6} - 4 \delta^{3} n^{5} + 5 \delta^{3} n^{4} - 5 \delta^{3} n^{2} + 4 \delta^{3} n - \delta^{3} - 2 \delta^{2} n^{6} + 5 \delta^{2} n^{5} - 5 \delta^{2} n^{4} + 2 \delta^{2} n^{3} + 4 \delta^{2} n^{2} - 7 \delta^{2} n + 3 \delta^{2} + \delta n^{6} - 2 \delta n^{5} + 3 \delta n^{4} - \delta n^{2} + 2 \delta n - 3 \delta + n^{5} + n^{4} + 2 n^{3} + 2 n^{2} + n + 1\right)}}
\expandafter\newcommand\csname cf@slope-C-unif\endcsname{\frac{- 2 b \delta^{2} n^{4} + 8 b \delta^{2} n^{3} - 6 b \delta^{2} n^{2} + 3 b \delta n^{4} - 10 b \delta n^{3} + 11 b \delta n^{2} - b n^{4} + 2 b n^{3} - 5 b n^{2} - c \delta^{3} n^{5} + 7 c \delta^{3} n^{4} - 18 c \delta^{3} n^{3} + 22 c \delta^{3} n^{2} - 13 c \delta^{3} n + 3 c \delta^{3} + c \delta^{2} n^{5} - 6 c \delta^{2} n^{4} + 20 c \delta^{2} n^{3} - 28 c \delta^{2} n^{2} + 19 c \delta^{2} n - 6 c \delta^{2} + c \delta n^{5} - c \delta n^{4} - 5 c \delta n^{3} + 12 c \delta n^{2} - 6 c \delta n + 3 c \delta - c n^{5} - c n^{3} - 2 c n^{2}}{2 \left(- \delta^{2} n^{5} + \delta^{2} n^{4} + 2 \delta^{2} n^{3} - 2 \delta^{2} n^{2} - \delta^{2} n + \delta^{2} + \delta n^{5} + 2 \delta n^{2} - \delta n - 2 \delta + n^{4} + 2 n^{3} + 2 n^{2} + 2 n + 1\right)}}
\expandafter\newcommand\csname cf@slope-D-unif\endcsname{\frac{2 b \delta^{2} n^{4} - 8 b \delta^{2} n^{3} + 6 b \delta^{2} n^{2} - 3 b \delta n^{4} + 10 b \delta n^{3} - 11 b \delta n^{2} + b n^{4} - 2 b n^{3} + 5 b n^{2} + c \delta^{3} n^{5} - 7 c \delta^{3} n^{4} + 18 c \delta^{3} n^{3} - 22 c \delta^{3} n^{2} + 13 c \delta^{3} n - 3 c \delta^{3} - c \delta^{2} n^{5} + 6 c \delta^{2} n^{4} - 20 c \delta^{2} n^{3} + 28 c \delta^{2} n^{2} - 19 c \delta^{2} n + 6 c \delta^{2} - c \delta n^{5} + c \delta n^{4} + 5 c \delta n^{3} - 12 c \delta n^{2} + 6 c \delta n - 3 c \delta + c n^{5} + c n^{3} + 2 c n^{2}}{2 \left(- \delta^{2} n^{5} + \delta^{2} n^{4} + 2 \delta^{2} n^{3} - 2 \delta^{2} n^{2} - \delta^{2} n + \delta^{2} + \delta n^{5} + 2 \delta n^{2} - \delta n - 2 \delta + n^{4} + 2 n^{3} + 2 n^{2} + 2 n + 1\right)}}
\expandafter\newcommand\csname cf@A-K1-center\endcsname{- \epsilon n^{2} \left(2 \epsilon n^{2} - 4 \epsilon n + 2 \epsilon - n^{2} + 4 n + 1\right)}
\expandafter\newcommand\csname cf@C-K1-center\endcsname{- \epsilon^{3} n^{5} + 5 \epsilon^{3} n^{4} - 10 \epsilon^{3} n^{3} + 10 \epsilon^{3} n^{2} - 5 \epsilon^{3} n + \epsilon^{3} + 2 \epsilon^{2} n^{5} - 9 \epsilon^{2} n^{4} + 18 \epsilon^{2} n^{3} - 18 \epsilon^{2} n^{2} + 8 \epsilon^{2} n - \epsilon^{2} + 6 \epsilon n^{4} - 9 \epsilon n^{3} + 10 \epsilon n^{2} - 3 \epsilon n + 2 n^{3} - 2 n^{2}}
\expandafter\newcommand\csname cf@lead-K1-center\endcsname{2 t + 6 + \frac{2}{t}}
\expandafter\newcommand\csname cf@corr-K1-center\endcsname{3 t^{2} + 11 t + 19 + \frac{6}{t}}
\expandafter\newcommand\csname cf@A-K1-leaf\endcsname{- \epsilon n^{2} \left(2 \epsilon^{2} n^{4} - 10 \epsilon^{2} n^{3} + 18 \epsilon^{2} n^{2} - 14 \epsilon^{2} n + 4 \epsilon^{2} - \epsilon n^{4} + 9 \epsilon n^{3} - 21 \epsilon n^{2} + 15 \epsilon n - 2 \epsilon - n^{3} + 8 n^{2} - 3 n\right)}
\expandafter\newcommand\csname cf@C-K1-leaf\endcsname{- \epsilon^{4} n^{7} + 8 \epsilon^{4} n^{6} - 27 \epsilon^{4} n^{5} + 50 \epsilon^{4} n^{4} - 55 \epsilon^{4} n^{3} + 36 \epsilon^{4} n^{2} - 13 \epsilon^{4} n + 2 \epsilon^{4} + 2 \epsilon^{3} n^{7} - 18 \epsilon^{3} n^{6} + 64 \epsilon^{3} n^{5} - 120 \epsilon^{3} n^{4} + 128 \epsilon^{3} n^{3} - 76 \epsilon^{3} n^{2} + 22 \epsilon^{3} n - 2 \epsilon^{3} + 10 \epsilon^{2} n^{6} - 50 \epsilon^{2} n^{5} + 103 \epsilon^{2} n^{4} - 109 \epsilon^{2} n^{3} + 55 \epsilon^{2} n^{2} - 9 \epsilon^{2} n + 14 \epsilon n^{5} - 39 \epsilon n^{4} + 42 \epsilon n^{3} - 13 \epsilon n^{2} + 6 n^{4} - 6 n^{3}}
\expandafter\newcommand\csname cf@lead-K1-leaf\endcsname{2 t + 8 + \frac{6}{t}}
\expandafter\newcommand\csname cf@corr-K1-leaf\endcsname{3 t^{2} + 13 t + 37 + \frac{42}{t}}
\expandafter\newcommand\csname cf@A-K1-unif\endcsname{- \epsilon n^{2} \left(2 \epsilon n^{2} - 8 \epsilon n + 6 \epsilon - n^{2} + 6 n - 1\right)}
\expandafter\newcommand\csname cf@C-K1-unif\endcsname{- \epsilon^{3} n^{5} + 7 \epsilon^{3} n^{4} - 18 \epsilon^{3} n^{3} + 22 \epsilon^{3} n^{2} - 13 \epsilon^{3} n + 3 \epsilon^{3} + 2 \epsilon^{2} n^{5} - 15 \epsilon^{2} n^{4} + 34 \epsilon^{2} n^{3} - 38 \epsilon^{2} n^{2} + 20 \epsilon^{2} n - 3 \epsilon^{2} + 8 \epsilon n^{4} - 19 \epsilon n^{3} + 22 \epsilon n^{2} - 7 \epsilon n + 4 n^{3} - 4 n^{2}}
\expandafter\newcommand\csname cf@lead-K1-unif\endcsname{2 t + 8 + \frac{4}{t}}
\expandafter\newcommand\csname cf@corr-K1-unif\endcsname{3 t^{2} + 13 t + 37 + \frac{20}{t}}
\expandafter\newcommand\csname cf@A-K2-center\endcsname{- 2 \epsilon n^{2} \left(\epsilon n^{2} - 2 \epsilon n + \epsilon + 2 n\right)}
\expandafter\newcommand\csname cf@C-K2-center\endcsname{- \left(\epsilon n^{2} - 2 \epsilon n + \epsilon + 2 n\right) \left(\epsilon^{2} n^{3} - 3 \epsilon^{2} n^{2} + 3 \epsilon^{2} n - \epsilon^{2} - 2 \epsilon n^{3} + 3 \epsilon n^{2} - 4 \epsilon n + \epsilon - n^{2} + n\right)}
\expandafter\newcommand\csname cf@lead-K2-center\endcsname{-\infty}
\expandafter\newcommand\csname cf@corr-K2-center\endcsname{\infty}
\expandafter\newcommand\csname cf@A-K2-leaf\endcsname{- \epsilon n^{2} \left(\epsilon n^{2} - 2 \epsilon n + \epsilon + 2 n\right) \left(2 \epsilon n^{2} - 6 \epsilon n + 4 \epsilon - n^{2} + 4 n - 1\right)}
\expandafter\newcommand\csname cf@C-K2-leaf\endcsname{- \left(\epsilon n^{2} - 2 \epsilon n + \epsilon + 2 n\right) \left(\epsilon^{3} n^{5} - 6 \epsilon^{3} n^{4} + 14 \epsilon^{3} n^{3} - 16 \epsilon^{3} n^{2} + 9 \epsilon^{3} n - 2 \epsilon^{3} - 2 \epsilon^{2} n^{5} + 12 \epsilon^{2} n^{4} - 26 \epsilon^{2} n^{3} + 28 \epsilon^{2} n^{2} - 14 \epsilon^{2} n + 2 \epsilon^{2} - 6 \epsilon n^{4} + 15 \epsilon n^{3} - 16 \epsilon n^{2} + 5 \epsilon n - 3 n^{3} + 3 n^{2}\right)}
\expandafter\newcommand\csname cf@lead-K2-leaf\endcsname{2 t + 6 + \frac{3}{t}}
\expandafter\newcommand\csname cf@corr-K2-leaf\endcsname{3 t^{2} + 8 t + 15 + \frac{9}{t}}
\expandafter\newcommand\csname cf@A-K2-unif\endcsname{- \epsilon n^{2} \left(2 \epsilon n^{2} - 8 \epsilon n + 6 \epsilon - n^{2} + 6 n - 1\right)}
\expandafter\newcommand\csname cf@C-K2-unif\endcsname{- \epsilon^{3} n^{5} + 7 \epsilon^{3} n^{4} - 18 \epsilon^{3} n^{3} + 22 \epsilon^{3} n^{2} - 13 \epsilon^{3} n + 3 \epsilon^{3} + 2 \epsilon^{2} n^{5} - 15 \epsilon^{2} n^{4} + 34 \epsilon^{2} n^{3} - 38 \epsilon^{2} n^{2} + 20 \epsilon^{2} n - 3 \epsilon^{2} + 8 \epsilon n^{4} - 19 \epsilon n^{3} + 22 \epsilon n^{2} - 7 \epsilon n + 4 n^{3} - 4 n^{2}}
\expandafter\newcommand\csname cf@lead-K2-unif\endcsname{2 t + 8 + \frac{4}{t}}
\expandafter\newcommand\csname cf@corr-K2-unif\endcsname{3 t^{2} + 13 t + 37 + \frac{20}{t}}
\makeatother

\newtheorem{theorem}{Theorem}
\newtheorem{lemma}[theorem]{Lemma}
\newtheorem{proposition}[theorem]{Proposition}
\newtheorem{corollary}[theorem]{Corollary}

\makeatletter
\def\blfootnote{\gdef\@thefnmark{}\@footnotetext}
\makeatother

\titleformat{\section}{\sffamily \fontsize{12}{12}\bfseries}{\thesection}{1em}{}
\titleformat{\subsection}{\sffamily \fontsize{10}{10.5}\bfseries}{\thesubsection}{1em}{}

\newcommand{\SI}{{\bf SI}}

\usepackage{tabularx}
\usepackage{xltabular}
\title{\bfseries\sffamily \LARGE Mixed updating unlocks cooperation on star graphs}
\date{}

\author[a,b,c]{David A. Brewster}

\affil[a]{John A. Paulson School of Engineering and Applied Sciences, Harvard University, Cambridge, MA~02138,~USA}
\affil[b]{Department of Molecular and Cellular Biology, Harvard University, Cambridge, MA~02138,~USA}
\affil[c]{Department of Organismic and Evolutionary Biology, Harvard University, Cambridge, MA~02138,~USA}

\begin{document}
\addtocontents{toc}{\protect\setcounter{tocdepth}{-1}}
\maketitle
\onehalfspacing

\vspace{-1.1cm}

\noindent
\textbf{%
Population structure and the governing updating rules decide whether selection favors cooperation.
The updating rules most studied in evolutionary graph theory are Birth-death (Bd) and death-Birth (dB),
which differ only by whether birth or death occurs first.
In the donation game, a cooperator pays a cost $c$ to give each neighbor a benefit $b$.
It is known that no regular graphs allow for cooperation to emerge under Bd updating,
whereas cooperation emerges under dB updating on large $k$-regular graphs if $b/c > k$.
On star graphs---a simple non-regular graph family---neither Bd nor dB allows for cooperation to emerge.
However, we prove that mixing the two updating rules allows for the evolution of cooperation on star graphs.
We solve the donation game exactly on a star with a hub and $n$ leaves under $\delta$-mixed updating,
where each time step independently uses dB updating with probability $\delta$ and Bd updating with probability $1-\delta$.
Under weak selection on large stars, a randomly placed cooperator is favored over neutral mutants and defectors if $b/c > 2t + 8 + 4/t$,
where $t \coloneqq (1 - \delta)n$ is the expected number of Bd steps in $n$ time steps.
During dB updates the leaves copy the hub, thus raising the payoff of a cooperating hub relative to a defecting hub.
During Bd updates a hub with a large payoff resists replacement.
Thus mixed updating helps cooperators.
Finally, we show that mixed updating also facilitates cooperation in some Prisoner's Dilemma, Snowdrift, and Stag Hunt games.
}

{\bf \blfootnote{Corresponding author e-mail address: dbrewster@g.harvard.edu}}

\section{Introduction}\label{sec:intro}

In natural populations, individuals interact with only a few neighbors.
Cells in a tissue, bacteria in a colony, and animals and humans in social groups all live in structured populations.
In evolutionary game theory, the fitness of an individual depends on the strategies of other individuals~\citep{nowak2006evolutionary}.
The evolution of cooperation is a central problem of evolutionary game theory~\citep{nowak2006five}.
A cooperator pays a cost to help others and therefore earns less than a defector with the same neighbors.
Population structure can favor cooperation, because cooperators can form clusters and help mostly other cooperators~\citep{nowak2006five,ohtsuki2006simple}.
Evolutionary games on graphs model a structured population and predict whether selection favors cooperation~\citep{ohtsuki2006simple,allen2017evolutionary}.

Population structure affects the fixation probability of a newly introduced mutant.
The fixation probability is the probability that the population is entirely composed of the introduced mutant.
In evolutionary graph theory, population structure is represented by a graph
  whose vertices represent the $N$ locations where the $N$ individuals in the population can reside and
  whose edges denote who can replace whom~\citep{lieberman2005evolutionary,nowak2006evolutionary}.
Each location is occupied by exactly one individual. 
The effects of population structure on fixation probabilities have been studied in both
the constant selection regime~\citep{hindersin2015most,adlam2015amplifiers,tkadlec2020limits,brewster2024fixation},
and the frequency-dependent selection regime~\citep{ohtsuki2006evolutionary,ohtsuki2006simple,allen2017evolutionary,allen2019evolutionary,allen2021fixation}.
The fixation probability also depends on the updating rule.
In each time step, one individual dies and the offspring of a neighbor takes the vacated vertex.
The updating rule specifies the order of the birth and death events.
Under death-Birth (dB) updating, an individual chosen uniformly at random dies and the neighbors of the dead individual compete for the vacancy in proportion to fitness.
Under Birth-death (Bd) updating, an individual is chosen to reproduce with probability proportional to fitness among the whole population, and the offspring replaces a neighbor chosen uniformly at random.
The two updating rules can lead to different fixation probabilities on the same graph~\citep{kaveh2015duality,yagoobi2023categorizing}.
For the evolution of cooperation, the two updating rules give opposite predictions on regular graphs---where each vertex has the same number of neighbors.
In the donation game, a cooperator pays a cost $c$ to give each neighbor a benefit $b$.
On a $k$-regular graph, dB updating favors cooperation in the donation game when $b/c > k$,
so the benefit-to-cost ratio must exceed the number of neighbors~\citep{ohtsuki2006simple}.
Bd updating never favors cooperation on $k$-regular graphs, for any arrangement of cooperators on the vertices~\citep{chen2016fixation}.

Natural populations need not follow a single updating rule.
When an individual dies from intrinsic causes such as age or disease, the offspring of a neighbor fills the vacancy, as in dB updating.
When the offspring of an individual displaces a living neighbor, the replacement follows Bd updating.
The rate of intrinsic death sets the share of dB steps and Bd steps~\citep{dew2025understanding}.
The spread of beliefs in human populations can follow either rule.
When a person abandons a belief and adopts the belief of an acquaintance, the belief spreads as in the voter model, the analogue of dB updating in opinion dynamics~\citep{antal2006evolutionary,sood2008voter}.
When a person converts an acquaintance by proselytizing, the belief spreads as in the invasion process, the analogue of Bd updating~\citep{antal2006evolutionary,sood2008voter}.
A model of such a population therefore needs dB steps and Bd steps in the same process.

In $\delta$-mixed updating, each time step is a dB step with probability $\delta$ and a Bd step otherwise.
Pure dB updating is the case $\delta = 1$, and pure Bd updating is the case $\delta = 0$.
The notion of $\delta$-mixed updating was first studied in the context of social dilemmas on regular graphs,
where the authors proved by pair approximation that cooperation on a $k$-regular graph is favored under mixed updating when $b/c > k/\delta$~\citep{zukewich2013consolidating}.
The critical ratio $k/\delta$ falls monotonically as $\delta$ grows.
Thus on regular graphs, pure dB updating has the lowest critical ratio and mixing only raises the critical ratio.
Fixation probabilities have been analyzed under $\delta$-mixed updating on all undirected graphs for neutral evolution and constant selection,
including exact explicit fixation probability formulas for star graphs~\citep{brewster2025mixedjournal}.
The $\delta$-mixed updating has also been studied in relation to amplification.
It is known that although under pure Bd updating there are graphs that amplify selection for all mutant selection advantages,
for all $\delta > 0$ amplification does not hold for all selection advantages~\citep{tkadlec2020limits}.
In a generalized mixed updating where $\delta = \Delta/(\varphi+\Delta)$ is not constant but depends on a death rate $\Delta\geq 0$ and the average fitness in the population $\varphi$,
stars with self-loops switch between amplifying and suppressing selection when $\Delta$ is close to $1/\sqrt{N}$~\citep{dew2025understanding}.

A star graph consists of one hub connected to $n \coloneqq N - 1$ leaves.
On the star, selection does not favor cooperation under pure dB updating or under pure Bd updating.
Under weak selection payoffs change fitness only slightly.
Under dB updating with averaged payoffs---accumulated payoffs divided by the number of neighbors---and weak selection,
the benefit $b$ drops out of the condition for selection to favor cooperation on a star,
so no benefit-to-cost ratio helps~\citep{fotouhi2018conjoining}.
Exact fixation probabilities on stars are known for constant selection~\citep{broom2008analysis,brewster2025mixedjournal} and for games under pure updating rules,
in which payoffs from interactions with neighbors determine fitness.
Under Bd updating with averaged payoffs, exact fixation probabilities are known for games on the star, the cycle, and the complete graph, with the Hawk-Dove game as the main example~\citep{broom2010evolutionary}.
Games on the star have also been studied under several updating rules~\citep{hadjichrysanthou2011evolutionary}.
For every two strategy game on the star, exact fixation probabilities are known under Bd updating and under dB updating~\citep{desouza2020fixation}.
The two updating rules give large differences in the fixation probabilities on the star~\citep{desouza2020fixation}.
To our knowledge, games on a star under mixed updating with $0 < \delta < 1$ have not been analyzed.

We derive exact fixation probabilities for the donation game on a finite star
  under $\delta$-mixed updating,
  accumulated payoffs,
  and fitness $f \coloneqq 1 - w + w\pi$ for an individual with payoff $\pi$ at selection strength $w$.
Pure dB updating and pure Bd updating fail to favor cooperation for complementary reasons.
Only in Bd steps does the large accumulated payoff of the hub enter the choice of the individual that reproduces.
Only dB steps make the leaves copy the hub,
so a cooperating hub fills the leaves with cooperators and a defecting hub replaces cooperating leaves with defectors.
Mixed updating provides Bd and dB steps in the same process.
When $b/c$ is large enough, weak selection then favors cooperation for every $\delta$ in an interval around $1 - \sqrt{2}/n$.
Inside this cooperation window, $\delta$-mixed updating favors cooperation whereas pure dB updating and pure Bd updating do not.
The width of the cooperation window is proportional to $1/N$.
On large stars, the critical benefit-to-cost ratio $(b/c)^\ast$ for a cooperator under uniform initialization approaches $2t + 8 + 4/t$, where $t \coloneqq (1 - \delta)n$.
The minimum of the critical ratio over $\delta$ approaches $8 + 4\sqrt{2} \approx 13.7$ as $N$ grows.
We locate the cooperation window analytically,
derive the mechanism behind the cooperation window in the limit of large $N$,
extend the exact solution to every two strategy game,
quantify the advantage of a cooperator at selection strengths that are not small,
and identify the conditions without which the cooperation window disappears.

\section{Model}\label{sec:model}

\subsection{Population structure}
We consider a population of $N$ individuals.
Each individual occupies one vertex of a graph.
Two individuals are neighbors when an edge joins the two vertices.
Neighbors interact with each other, and an offspring can only be placed on a vertex adjacent to the vertex of the parent.
We study the star graph (\cref{fig:model}a).
One vertex---the \emph{hub}---forms an edge with each of the other vertices---the \emph{leaves}.
The hub has $n$ neighbors and each leaf has one neighbor.

\subsection{Strategies and payoffs}
Each individual is either a cooperator ($C$) or a defector ($D$).
Interactions follow the donation game.
In each interaction with a neighbor, a cooperator pays a cost $c$ and the neighbor receives a benefit $b$.
In each interaction with a neighbor, a defector pays a cost $0$ and the neighbor receives a benefit $0$.
We assume $b > c > 0$.
The payoff $\pi$ of an individual is the total benefit received from all neighbors minus the total cost paid to all neighbors.
We call payoffs summed over all neighbors accumulated payoffs.
At the same vertex and with the same neighbors, a defector earns $c$ more per neighbor than a cooperator earns.
Every individual in a population of all cooperators earns $b - c > 0$ per neighbor, and every individual in a population of all defectors earns $0$.
A social dilemma is a game in which a population of cooperators has higher payoffs than a population of defectors,
but a defector has higher payoff than a cooperator no matter the interaction partner.
The donation game is a standard model of a social dilemma.

On a star, let $s \in \{C, D\}$ denote the strategy of the hub and let $i$ denote the number of cooperating leaves.
A cooperating hub earns $i\,b - n\,c$ and a defecting hub earns $i\,b$.
A cooperating leaf earns $b - c$ when the hub cooperates and $-c$ when the hub defects.
A defecting leaf earns $b$ when the hub cooperates and $0$ when the hub defects.
The payoff of the hub therefore grows in proportion to $n$, and the payoff of a leaf does not grow with $n$.

\subsection{Fitness and selection strength}
Payoffs affect reproduction through fitness.
An individual with payoff $\pi$ has fitness $f \coloneqq 1 - w + w\,\pi$, where $w$ is the selection strength.
At $w = 0$ every individual has fitness 1 and payoffs have no effect on the dynamics, and we call this case neutral evolution.
A larger $w$ gives payoffs a larger effect on fitness.
The bound $0 \leq w < 1/(1 + n\,c)$ keeps every fitness positive, and we assume the bound throughout.
The dynamics depend on $b$, $c$, and $w$ only through the ratio $b/c$ and the quantity $w\,c/(1-w)$,
so we set $c = 1$ without loss of generality (see \SI{} for details).

\subsection{Updating}
The population changes in discrete time steps.
In each time step, one individual is born and one individual dies, so the population size remains $N$.
An offspring inherits the strategy of its parent.
Under death-Birth (dB) updating, an individual chosen uniformly at random dies.
The neighbors of the dead individual then compete for the vacated vertex.
On a star, each individual dies with probability $1/N$ in a dB step.
When a leaf individual dies, the offspring of the hub is placed on that leaf.
When the hub individual dies, an offspring of leaf $\ell$ fills the vacated hub with probability $f_\ell/\sum_{k} f_k$,
where the sum runs over the $n$ leaves (\cref{fig:model}b).

Under Birth-death (Bd) updating, an individual is chosen to reproduce with probability proportional to fitness among all $N$ individuals.
The offspring then replaces a neighbor of the parent chosen uniformly at random.
On the star, leaf $\ell$ reproduces with probability $f_\ell/\sum_{k} f_k$ in a Bd step,
where the sum runs over all $N$ individuals, and the offspring of a leaf always replaces the hub.
The hub reproduces with probability $f_h/\sum_{k} f_k$, and the offspring of the hub replaces each leaf with probability $1/n$ (\cref{fig:model}c).

Under $\delta$-mixed updating, each time step is a dB step with probability $\delta$ and a Bd step with probability $1 - \delta$,
independently of all other steps~\citep{zukewich2013consolidating}.
A configuration of the population assigns a strategy to every vertex.
The transition probabilities of $\delta$-mixed updating are $T_\delta \coloneqq \delta\,T_{\dB} + (1 - \delta)\,T_{\Bd}$,
where $T_{\dB}$ and $T_{\Bd}$ are the transition probabilities of pure dB and pure Bd updating.
The value $\delta = 1$ yields pure dB updating and the value $\delta = 0$ yields pure Bd updating.
On the star we also use the quantity $t \coloneqq (1 - \delta)\,n$ which is the expected number of Bd steps in $n$ time steps
under $\delta$-mixed updating.

\subsection{States and fixation}
Exchanging two leaves does not change the dynamics, so the configuration of the population is described by the state $(s, i)$ (\cref{fig:model}a).
Here $s$ is the strategy of the hub and $i \in \{0, 1, \dots, n\}$ is the number of cooperating leaves.
A time step changes the strategy of at most one individual.
From state $(C, i)$ the process can move only to $(C, i + 1)$, when an offspring of the cooperating hub replaces a defecting leaf, or to $(D, i)$, when an offspring of a defecting leaf replaces the hub.
From state $(D, i)$ the process can move only to $(C, i)$, when an offspring of a cooperating leaf replaces the hub, or to $(D, i - 1)$, when an offspring of the defecting hub replaces a cooperating leaf (\cref{fig:model}d).
In state $(C, n)$ every individual cooperates, and in state $(D, 0)$ every individual defects.
States $(C, n)$ and $(D, 0)$ are absorbing states, and the process reaches one of the two absorbing states with probability $1$.
The sequence of states $(s, i)$ together with the transition probabilities forms a Markov chain on $2N$ states.
Cooperators fix (i.e., fixation) when the process reaches $(C, n)$, and defectors fix (i.e., extinction) when the process reaches $(D, 0)$.

A single cooperator in a population of defectors starts in state $(C, 0)$ when the cooperator occupies the hub
and in state $(D, 1)$ when the cooperator occupies a leaf.
We call a start at each vertex with probability $1/N$ uniform initialization.
Under uniform initialization, a cooperator starts at the hub with probability $1/N$ and at a leaf with probability $n/N$.
The fixation probability $\fix_C$ is the probability of reaching $(C, n)$ from the starting state.
Likewise, a single defector in a population of cooperators starts in state $(D, n)$ at the hub and in state $(C, n - 1)$ at a leaf,
and the fixation probability $\fix_D$ is the probability of reaching $(D, 0)$ from the starting state.
We write $\fix_C^{\mathrm{hub}}$ and $\fix_C^{\mathrm{leaf}}$ for the fixation probability of a single cooperator
that starts at the hub and at a leaf, respectively.
Similarly, we write $\fix_D^{\mathrm{hub}}$ and $\fix_D^{\mathrm{leaf}}$ for the fixation probability of a single defector
that starts at the hub and at a leaf, respectively.

\subsection{When selection favors cooperation}
Selection favors a mutant strategy when the mutant fixes more often than a mutant with no effect on fitness.
The neutral fixation probability $\fix^0$ is the fixation probability at $w = 0$ from the same starting vertex at the same $\delta$.
On the star $\fix^0$ depends on the starting vertex~\citep{brewster2025mixedjournal}, and only uniform initialization yields $\fix^0 = 1/N$.
A cooperator is favored over neutral when $\fix_C > \fix^0$.
A cooperator is favored over a defector when $\fix_C > \fix_D$ for a cooperator and a defector starting at the same kind of vertex.
The comparison with a neutral mutant and the comparison with a defector are not equivalent, and we report the result of each comparison.

Most of our results concern weak selection.
Under weak selection, the selection strength $w$ is small, so payoffs change fitness only slightly.
For small $w$, the fixation probability of a cooperator expands as $\fix_C = \fix^0 + w\,(d\fix_C/dw)|_{w = 0} + O(w^2)$.
A cooperator is therefore favored over neutral for every sufficiently small $w > 0$ when the slope $d\fix_C/dw$ at $w = 0$ is positive, and disfavored when the slope is negative.
The critical benefit-to-cost ratio $(b/c)^*$ is the value of $b/c$ at which the slope changes sign.
Weak selection is the standard regime for exact results on games in structured populations~\citep{ohtsuki2006simple,allen2017evolutionary}.

\section{Results}\label{sec:results}

\subsection{Exact fixation probabilities on star graphs}

We derive exact formulas for star graphs.
At $w = 0$ and given a change of state, the probability of each of the two possible changes does not depend on the number $i$ of cooperating leaves (\SI{}~\cref{app:branch}).
Let $B \coloneqq [1 - \delta + \delta n]/[(1-\delta)n + \delta]$, and let $\phi(s, i)$ be the number $i$ of cooperating leaves plus $B$ when the hub cooperates, so $\phi(C, i) \coloneqq i + B$ and $\phi(D, i) \coloneqq i$.
At $w = 0$ the quantity $\phi$ is a martingale, and the fixation probability of cooperators from state $(s, i)$ is $h^0(s, i) = \phi(s, i)/(n + B)$, so $h^0(C, i) = (i + B)/(n + B)$ and $h^0(D, i) = i/(n + B)$.
At the starting state of a cooperator at the hub and at the starting state of a cooperator at a leaf, the two formulas recover the neutral fixation probabilities on the star of ref.~\citep{brewster2025mixedjournal}.
Differentiating the first-step equations once in $w$ at $w = 0$ then yields closed forms for the slope $d\fix/dw$ at $w = 0$ from every state (\SI{}~\cref{app:derivation}).

\subsection{Pure dB updating and pure Bd updating do not favor cooperation}

We say that an updating rule is blind to the benefit on a graph when the slope $d\fix_C/dw$ at $w = 0$ does not depend on $b$ for any placement.
\begin{theorem}[Pure dB updating is blind to the benefit]\label{thm:dB}
Let $\delta = 1$ and $n \geq 2$.
Then
\begin{equation}
\frac{d\fix_C^{\mathrm{hub}}}{dw}\Big|_{w=0} = -\frac{c\,(n-1)}{4(n+1)}
\qquad\text{and}\qquad
\frac{d\fix_C^{\mathrm{leaf}}}{dw}\Big|_{w=0} = -\frac{3c\,(n-1)}{4n(n+1)}.
\end{equation}
\end{theorem}

\begin{corollary}[Pure dB updating never favors a cooperator]\label{cor:dBnever}
Let $\delta = 1$, $n \geq 2$, and $c > 0$.
For every $b$, and for a start at the hub, a start at a leaf, or uniform initialization,
\begin{equation}
\frac{d\fix_C}{dw}\Big|_{w=0} < 0
\qquad\text{and}\qquad
\frac{d(\fix_C - \fix_D)}{dw}\Big|_{w=0} < 0.
\end{equation}
\end{corollary}
The proofs of \cref{thm:dB} and \cref{cor:dBnever} are in \SI{}~\cref{app:theorems}.
The only dB step in which fitness matters on a star is the step in which the hub dies and the leaves compete.
Every competing leaf has received the same benefit from the hub, so the payoff difference between a cooperating leaf and a defecting leaf does not contain $b$, and only the cost separates cooperating leaves from defecting leaves (\cref{fig:model}b).
\Cref{thm:dB} and \cref{cor:dBnever} extend the known result that dB updating does not favor cooperation on the star~\citep{fotouhi2018conjoining} from averaged payoffs to accumulated payoffs, to every placement, and to the comparison with a neutral mutant and the comparison with a defector.

\begin{theorem}[A larger benefit hurts under pure Bd updating]\label{thm:Bd}
Let $\delta = 0$, $n \geq 2$, and $b, c > 0$.
For a start at the hub, a start at a leaf, or uniform initialization,
\begin{equation}
\frac{d\fix_C}{dw}\Big|_{w=0} < 0
\qquad\text{and}\qquad
\frac{\partial}{\partial b}\,\frac{d\fix_C}{dw}\Big|_{w=0} < 0.
\end{equation}
\end{theorem}
The proof of \cref{thm:Bd} is in \SI{}~\cref{app:theorems}.
A larger benefit hurts a single cooperator, because the benefit given by the cooperator mostly raises the fitness of neighboring defectors.

\begin{theorem}[Under uniform initialization the two comparisons agree]\label{thm:antisym}
Let $n \geq 2$ and $0 \leq \delta \leq 1$.
Under uniform initialization, for every $b$ and $c$,
\begin{equation}
\frac{d(\fix_C + \fix_D)}{dw}\Big|_{w=0} = 0
\qquad\text{and}\qquad
\frac{d(\fix_C - \fix_D)}{dw}\Big|_{w=0} = 2\,\frac{d\fix_C}{dw}\Big|_{w=0}.
\end{equation}
\end{theorem}
The proof of \cref{thm:antisym} is in \SI{}~\cref{app:antisym}.
Under uniform initialization a cooperator is favored over a defector exactly when the cooperator is favored over a neutral mutant, to first order in $w$.
For a start at the hub the two comparisons differ.
A cooperator at the hub is never favored over a defector, for every $\delta$ and every $b > c > 0$ (\SI{}~\cref{thm:hubK2}, \cref{fig:placement}d).
A defector at the hub of a star of cooperators always fixes more readily than a cooperator at the hub of a star of defectors.
From here on the single cooperator starts under uniform initialization unless another start is named.

\subsection{Mixing opens a cooperation window near pure dB updating}

Write $\varepsilon \coloneqq 1 - \delta$.
For a cooperator under uniform initialization, define the polynomials in $\varepsilon$ and $n$
\begin{align*}
U &\coloneqq \varepsilon\, n^2 \big[(n^2 - 6n + 1) - 2\varepsilon (n-1)(n-3)\big],\\
V &\coloneqq 4n^2(n-1) + \varepsilon\, n (8n^3 - 19n^2 + 22n - 7)\\
&\quad + \varepsilon^2 (n-1)(2n^4 - 13n^3 + 21n^2 - 17n + 3) - \varepsilon^3 (n-1)^4 (n-3).
\end{align*}
The slope of $\fix_C$ at $w = 0$ equals $b\,U - c\,V$ times a positive factor and therefore has the sign of $b\,U - c\,V$ (\SI{}~\cref{thm:exactunif}).
The polynomial $V$ is positive for every $n \geq 2$ and every $\delta$ (\SI{}~\cref{lem:Cposunif}).
A cooperator is favored if and only if $U > 0$ and $b/c > V/U$.
Positivity of $U$ requires $n^2 - 6n + 1 > 0$ and $\varepsilon < (n^2 - 6n + 1)/[2(n-1)(n-3)]$.
No star with $N \leq 6$ therefore favors a cooperator at any $\delta$ and any benefit (\SI{}~\cref{cor:minNuni}).
\Cref{tab:minimalN} lists the smallest population size for every placement and every comparison, together with the smallest critical benefit-to-cost ratio at the smallest population size (\SI{}~\cref{cor:minNuni,cor:minN}).
At those minimal sizes the critical ratios are large.
At fixed $N$ and $b/c$, the favorable range of $\delta$ is the set of $\delta$ where a cooperator is favored.
The favorable range of $\delta$ is narrow and lies close to $\delta = 1$ (\cref{fig:window}b).
The numerator $b\,U - c\,V$ is a cubic polynomial in $\varepsilon$ with negative values at $\varepsilon = 0$ and at $\varepsilon = 1$ (\SI{}~\cref{app:theorems}).
A cubic polynomial with negative values at the two ends of an interval has zero roots or two roots in the interval, counted with multiplicity.
The favorable range is therefore empty or a single interval for every $N$ and every $b/c$.

\begin{table}[t]
\centering
\caption{\textbf{Smallest stars on which weak selection can favor cooperation.}
For each placement of the single cooperator and each comparison, the table provides the condition on the number of leaves $n \coloneqq N - 1$, the smallest population size $N$ that satisfies the condition, and the smallest critical benefit-to-cost ratio $(b/c)^*$ over all $\delta$ at that population size.
Under uniform initialization the comparison with a neutral mutant and the comparison with a defector have the same first-order term in $w$ for every $n$ and $\delta$ (\SI{}~\cref{app:theorems}).}
\label{tab:minimalN}
\begin{tabular}{l>{\raggedright\arraybackslash}p{2.9cm}ccc}
\toprule
placement & comparison & condition on $n$ & smallest $N$ & \begin{tabular}[b]{@{}c@{}}smallest $(b/c)^*$\\at that $N$\end{tabular} \\
\midrule
uniform initialization & over neutral or over a defector & $n^{2} \left(n^{2} - 6 n + 1\right) > 0$ & $7$ & $2777.7$ \\
hub & over neutral & $n^{2} \left(n^{2} - 4 n - 1\right) > 0$ & $6$ & $115.8$ \\
leaf & over a defector & $2 n^{3} \left(n^{2} - 4 n + 1\right) > 0$ & $5$ & $529.7$ \\
leaf & over neutral & $n^{3} \left(n^{2} - 8 n + 3\right) > 0$ & $9$ & $195.5$ \\
\bottomrule
\end{tabular}

\end{table}

\subsection{The width of the cooperation window is proportional to $1/N$}

Write $t \coloneqq (1 - \delta)n$, and write $(b/c)^* \coloneqq V/U$ for the critical ratio under uniform initialization.
\begin{theorem}[Scaling law of the critical ratio]\label{thm:scaling}
Let $t > 0$ be fixed, and start the cooperator under uniform initialization.
As $n \to \infty$,
\begin{equation}
(b/c)^*(t, n) \;=\; 2t + 8 + \frac{4}{t} \;+\; \frac{1}{n}\Big(3t^2 + 13t + 37 + \frac{20}{t}\Big) \;+\; O(1/n^2).
\end{equation}
\end{theorem}

\begin{corollary}[Smallest critical ratio]\label{cor:minratio}
Start the cooperator under uniform initialization.
As $n \to \infty$, the minimum of $(b/c)^*$ over all $\delta$ with $U > 0$ equals $8 + 4\sqrt{2} + (43 + 23\sqrt{2})/n + O(1/n^2)$.
\end{corollary}
The proofs of \cref{thm:scaling} and \cref{cor:minratio} are in \SI{}~\cref{app:theorems}.
Plotted against $t$, the exact critical ratios for different $N$ approach a single curve as $N$ grows (\cref{fig:window}a).
The limiting curve $2t + 8 + 4/t$ has minimum $8 + 4\sqrt{2} \approx 13.66$ at $t = \sqrt{2}$.

\begin{corollary}[Leading-order rule under uniform initialization]\label{cor:unif}
Let $t > 0$ be fixed, and start the cooperator under uniform initialization.
If $b/c > 2t + 8 + 4/t$, then for every large enough $n$ at $\delta = 1 - t/n$,
\begin{equation}
\frac{d\fix_C}{dw}\Big|_{w=0} > 0 \qquad\text{and}\qquad \frac{d(\fix_C - \fix_D)}{dw}\Big|_{w=0} > 0.
\label{eq:unif}
\end{equation}
If $b/c < 2t + 8 + 4/t$, the two slopes are negative for every large enough $n$ at $\delta = 1 - t/n$.
The minimum of $2t + 8 + 4/t$ over $t > 0$ equals $8 + 4\sqrt{2}$, at $t = \sqrt{2}$.
\end{corollary}

\begin{corollary}[Cooperation window in $\delta$]\label{cor:window}
Let $b/c = r > 8 + 4\sqrt{2}$ and $t > 0$.
Then $2t + 8 + 4/t < r$ if and only if $t_- < t < t_+$, where $t_\pm \coloneqq [(r - 8) \pm \sqrt{r^2 - 16r + 32}]/4$.
The endpoints satisfy $t_- t_+ = 2$.
\end{corollary}
The proofs of \cref{cor:unif} and \cref{cor:window} are in \SI{}~\cref{app:theorems}.
By \cref{cor:unif}, to leading order in $1/n$ a cooperator is favored exactly on the cooperation window $t_- < t < t_+$.
The cooperation window is symmetric about $t = \sqrt{2}$ on a logarithmic scale of $t$, because $t_- t_+ = 2$, and $t = \sqrt{2}$ corresponds to $\delta = 1 - \sqrt{2}/n$.
The critical ratio grows without bound as $t \to 0$ and as $t \to \infty$, so the cooperation window has a finite lower end and a finite upper end.
Pure dB updating is the limit $t = 0$, and pure Bd updating is the limit $t = n$.
The cooperation window excludes pure dB updating and pure Bd updating for every ratio.
In terms of $\delta$, cooperation needs $1 - \delta$ between $t_-/n$ and $t_+/n$, so $1 - \delta$ is proportional to $1/N$ (\cref{fig:window}b).

For a cooperator at the hub and for a cooperator at a leaf, the leading-order critical ratio has the same form as $2t + 8 + 4/t$, with different constants (\cref{fig:placement}a to c).
For a cooperator at the hub the critical ratio is $2t + 6 + 2/t$, with minimum 10 at $t = 1$ (\SI{}~\cref{thm:largeother}).
For a cooperator at a leaf the critical ratio is $2t + 8 + 6/t$ in the comparison with a neutral mutant and $2t + 6 + 3/t$ in the comparison with a defector (\SI{}~\cref{thm:largeother}).
A cooperator at the hub is never favored over a defector (\SI{}~\cref{thm:hubK2}).
A cooperator under uniform initialization is favored over a defector on every large enough star with $b/c > 2t + 8 + 4/t$ (\cref{cor:unif}).

\subsection{Mixing combines assortment with hub protection}\label{sec:mechanism}

The leading-order critical ratio $2t + 8 + 4/t$ also follows from the limit of the chain as $n \to \infty$ at fixed $t$ (\SI{}~\cref{app:mechanism}).
Write $x$ for the fraction of cooperating leaves, write $H \coloneqq 1$ when the hub cooperates and $H \coloneqq 0$ when the hub defects, and count time $\tau$ in units of $n$ time steps.
As $n \to \infty$ at fixed $t$, the pair $(H, x)$ follows a process in which $x$ changes continuously and $H$ changes by jumps.
We call the process the limit process, and the process at $w = 0$ the neutral limit process.
In the neutral limit process each leaf dies in a dB step at rate 1 per unit of $\tau$, and an offspring of the hub fills the vacated leaf, so $dx/d\tau = H - x$ between replacements of the hub (\cref{fig:mechanism}a).
The hub is replaced at total rate $1 + t$.
Deaths of the hub in dB steps contribute rate 1, and births by leaves onto the hub in Bd steps contribute rate $t$.
The offspring replacing the hub comes from a cooperating leaf with probability $x$, so $H$ jumps from 1 to 0 at rate $(1 + t)(1 - x)$ and from 0 to 1 at rate $(1 + t)\,x$.
An offspring of the hub replaces a given leaf in a Bd step at rate $t/n$, so births by the hub onto leaves in Bd steps vanish in the limit.
Hub-leaf assortment means that a cooperating hub has a larger fraction of cooperating leaves than a defecting hub has.
The refills of vacated leaves in dB steps therefore build hub-leaf assortment.

Under uniform initialization the cooperator starts at a leaf with probability $n/N$.
A cooperator at a leaf among defectors is lost at rate 1, when the leaf dies in a dB step and an offspring of the defecting hub fills the vacated leaf.
The cooperator takes the hub at rate $(1 + t)/n$, the rate of replacement of the hub times the fraction $1/n$ of cooperating leaves.
A cooperator at a leaf therefore reaches the hub with probability close to $(1 + t)/n$.
After the cooperator takes the hub, the process continues as from a start at the hub.

In a Bd step a leaf is chosen to reproduce with probability proportional to fitness, and the offspring replaces the hub.
The accumulated payoff of the hub grows in proportion to $n$ and enters the total fitness of all $N$ individuals.
A large payoff of the hub therefore lowers the probability of a replacement of the hub in a Bd step.
We call the decrease of this probability, relative to a neutral hub, hub protection.
Protection of a defecting hub works against cooperation.
Every leaf receives the same benefit $b\,H$ from the hub.
The benefit received by the leaves therefore never changes the strategy of the leaf replacing the hub.
In a dB step in which the hub dies, the payoff difference between a cooperating leaf and a defecting leaf is $-c$, with no $b$ in the difference (\cref{thm:dB}).
In a Bd step the benefit received by the leaves changes the probability of a replacement of the hub only by a term of order $1/n$.

Benefits protect the hub, the cost paid by a cooperating hub weakens the hub, and the cost paid by cooperating leaves weakens the leaves.
Each of the three effects changes the fixation probability of cooperators by a small amount at every step in which fitness acts.
The first-order term of the fixation probability is the expected sum of the small changes over a whole trajectory, from the starting state until fixation.
In the limit process a trajectory has many steps and each change is small, so the sum becomes an integral over time.
To first order in $w$ the integral can be taken along the neutral limit process.
An exposure is the expected accumulated value of a function of $H$ and $x$ over the time of a trajectory.
Under uniform initialization the fixation probability and every expected integral are of order $1/N$, so we multiply each expected integral by $N$.
The three exposures are
\begin{equation}
K_b \coloneqq N\,\mathbb{E}\int x(H - x)\,d\tau, \qquad K_h \coloneqq N\,\mathbb{E}\int H(1 - x)\,d\tau, \qquad K_l \coloneqq N\,\mathbb{E}\int x(1 - x)\,d\tau,
\end{equation}
where the expected value is over the uniform start and the neutral limit process.
The subscripts $b$, $h$, and $l$ stand for benefit, hub, and leaf.
No exposure tracks the benefit $b\,H$ received by a leaf, because the benefit received by a leaf has no first-order effect on the replacement of the hub in the limit.
In the neutral limit process the fixation probability of cooperators from the state $(H, x)$ is $[(1 + t)x + H]/(2 + t)$ (\SI{}~\cref{app:mechanism}).
Each switch of the strategy at the hub therefore changes the fixation probability of cooperators by $1/(2 + t)$.
\Cref{tab:exposures} lists, for each exposure, the payoff term, the factor of the payoff term on the reproduction probability of a leaf, and the change in the probability of a switch at the hub.
The exposure $K_b$ accumulates hub-leaf assortment through the integrand $x(H - x)$.
The benefit and the cost of the hub act only in Bd steps, at rate $t$.
The cost of the leaves acts at every replacement of the hub, at rate $1 + t$.
Multiplying each exposure by the rate, by $b$ or $-c$, and by $1/(2 + t)$ and adding the three contributions gives \cref{prop:mechanism}.

\begin{table}[t]
\centering
\caption{\textbf{Each exposure accumulates the change in the probability of a switch at the hub caused by one payoff term.}
The variable $x$ is the fraction of cooperating leaves.
The variable $H$ equals 1 for a cooperating hub and 0 for a defecting hub.
Every change is first order in $w$ as $n \to \infty$ at fixed $t$.
Without selection, the offspring that replaces the hub comes from a defecting leaf with probability $1 - x$ and from a cooperating leaf with probability $x$.
Each change equals the probability of the switch with the factor minus the probability of the switch without selection.
A switch $C \to D$ requires a cooperating hub and has weight $H$.
A switch $D \to C$ requires a defecting hub and has weight $1 - H$.
In each row, $b$ or $-c$ times the integrand equals the weighted change of $D \to C$ minus the weighted change of $C \to D$, per unit of $w$.
The derivation of every row is in \SI{}~\cref{app:replacements}.}
\label{tab:exposures}
\small
\setlength{\tabcolsep}{4pt}
\begin{tabular}{llcccl}
\toprule
exposure & payoff term & \begin{tabular}[b]{@{}c@{}}factor on the\\reproduction\\probability\end{tabular} & \begin{tabular}[b]{@{}c@{}}change in the\\probability of\\$C \to D$ per step\end{tabular} & \begin{tabular}[b]{@{}c@{}}change in the\\probability of\\$D \to C$ per step\end{tabular} & integrand \\
\midrule
$K_b$ & benefit $b$ to the hub & \begin{tabular}[t]{@{}c@{}}$1 - w\,b\,x$\\every leaf\end{tabular} & $-w\,b\,x(1 - x)$ & $-w\,b\,x^2$ & \begin{tabular}[t]{@{}l@{}}$H\,x(1 - x)$\\$-\,(1 - H)\,x^2$\\$=x(H - x)$\end{tabular} \\
\addlinespace
$K_h$ & cost $c$ of the hub & \begin{tabular}[t]{@{}c@{}}$1 + w\,c\,H$\\every leaf\end{tabular} & $+w\,c\,(1 - x)$ & $0$ & $H(1 - x)$ \\
\addlinespace
$K_l$ & cost $c$ of a leaf & \begin{tabular}[t]{@{}c@{}}$1 - w\,c$\\cooperating\\leaves\end{tabular} & $+w\,c\,x(1 - x)$ & $-w\,c\,x(1 - x)$ & \begin{tabular}[t]{@{}l@{}}$H\,x(1 - x)$\\$+\,(1 - H)\,x(1 - x)$\\$=x(1 - x)$\end{tabular} \\
\bottomrule
\end{tabular}
\end{table}

\begin{proposition}[Selection through the exposures]\label{prop:mechanism}
Start the cooperator under uniform initialization.
As $n \to \infty$ at fixed $t$,
\begin{equation}
N\,\frac{d\fix_C}{dw}\Big|_{w=0} \;-\; \frac{b\,t\,K_b - c\,\big(t\,K_h + (1+t)\,K_l\big)}{2 + t} \;\to\; 0.
\label{eq:mechanism}
\end{equation}
\end{proposition}

\begin{lemma}[Values of the exposures]\label{lem:exposures}
Under uniform initialization the neutral fixation probability is $\fix^0 = 1/N$.
As $n \to \infty$ at fixed $t$, the exposures converge to $K_b = 1/2$, $K_h = (3 + t)/2$, and $K_l = (4 + t)/2$.
\end{lemma}

Setting the limit of \cref{eq:mechanism} to zero and substituting the exposures of \cref{lem:exposures} gives the critical ratio as $n \to \infty$ at fixed $t$,
\begin{equation}
\Big(\frac{b}{c}\Big)^{*} \;\to\; \frac{K_h}{K_b} + \frac{1 + t}{t}\,\frac{K_l}{K_b} \;=\; (3 + t) + \frac{(1 + t)(4 + t)}{t} \;=\; 2t + 8 + \frac{4}{t}.
\label{eq:mechratio}
\end{equation}
The proofs of \cref{prop:mechanism} and \cref{lem:exposures} are in \SI{}~\cref{app:mechanism}.
Because $dx/d\tau = H - x$, the integral of $x(H - x)\,d\tau$ equals the integral of $x\,dx$, so the integral equals the change of $x^2/2$ along the trajectory.
The fraction $x$ starts at 0 or at $1/n$ and ends at 1 when cooperators fix and at 0 when defectors fix.
Cooperators fix with probability $\fix^0 = 1/N$, so $K_b = N\fix^0/2 = 1/2$ to leading order.
The same calculation for the product $Hx$ must add the sudden changes of $Hx$ at replacements of the hub, and the calculation gives $K_h = (3 + t)/2$ and $K_l = (4 + t)/2$.
The critical ratio is the sum of the hub-cost share $3 + t = K_h/K_b$ and the leaf-cost share $(1 + t)(4 + t)/t = (1 + t)K_l/(t K_b)$.
For a cooperator at the hub the leaf-cost share is $(1 + t)(2 + t)/t$, and the critical ratio is $2t + 6 + 2/t$ (\SI{}~\cref{app:mechanism}).
The additional leaf-cost share $2(1 + t)/t$ under uniform initialization comes from the cost paid by a cooperator at a leaf until the leaf dies or the cooperator takes the hub.
The hub-cost share $3 + t$ grows with $t$, because a hub replaced at rate $1 + t$ leaves less time for the leaves to copy the hub.
The leaf-cost share $(1 + t)(4 + t)/t$ diverges as $t \to 0$, because the leaves compete at every replacement of the hub while the benefit acts only in Bd steps.
Pure dB updating is the limit $t \to 0$.
Pure dB updating has assortment and no hub protection, because under dB updating the hub's payoff never enters a competition.
Large values of $t$ approach pure Bd updating at $t = n$.
Large values of $t$ give hub protection and little assortment, because the hub is replaced at rate $1 + t$ while the leaves copy the hub at rate 1.
The critical ratio is smallest at $t = \sqrt{2}$, where the growth of the hub-cost share balances the decline of the leaf-cost share.
The derivation holds in the limit of large $N$, and every prediction of the limit process agrees with the exact chain on large stars (\cref{fig:mechanism}).

\subsection{Mixing favors cooperation in every social dilemma}\label{sec:games}

A general two strategy game assigns a payoff to one interaction between an individual and a neighbor.
The payoff of an individual with strategy $X$ from one interaction with a neighbor with strategy $Y$ is the entry in row $X$ and column $Y$ of the payoff matrix
\begin{equation}
\begin{array}{c|cc}
 & C & D \\ \hline
C & R & S \\
D & T & P
\end{array}
\label{eq:gamematrix}
\end{equation}
An individual with $k_C$ cooperating neighbors and $k_D$ defecting neighbors therefore has accumulated payoff $k_C\,R + k_D\,S$ as a cooperator and $k_C\,T + k_D\,P$ as a defector.
The donation game is the case $R = b - c$, $S = -c$, $T = b$, and $P = 0$.
On the star every payoff is linear in the number $i$ of cooperating leaves, so the derivation of \SI{}~\cref{app:derivation} extends to every two strategy game (\SI{}~\cref{app:games}).
For a single cooperator and for a single defector starting at the hub, starting at a leaf, or under uniform initialization, the slopes are exact ratios of polynomials in $n$ and $\delta$ and are linear in $R$, $S$, $T$, and $P$.

Under pure dB updating the slope $d\fix_C/dw$ at $w = 0$ depends on the game, for every placement, only through $R - T$ and $S - P$, with positive coefficients, so pure dB updating favors a cooperator whenever $R > T$ and $S > P$ (\SI{}~\cref{thm:gamesdB,cor:gamesdBsign}).

\begin{theorem}[Two strategy games on a large star]\label{thm:games}
Let $t \geq 0$ be fixed, and start the cooperator under uniform initialization.
To leading order in $1/n$, the derivative $d\fix_C/dw|_{w=0}$ is positive if and only if
\begin{equation}
(t+4)(2t+1)\,R + (4t^2 + 15t + 8)\,S - 2(t+1)(t+2)\,T - 2(t+4)(2t+1)\,P \;>\; 0 .
\label{eq:games}
\end{equation}
\end{theorem}
The proof of \cref{thm:games} is in \SI{}~\cref{app:games}.
For the donation game the left side of \cref{eq:games} equals $3t\,b - 6(t^2 + 4t + 2)\,c$, and the condition becomes the rule $b/c > 2t + 8 + 4/t$ of \cref{cor:unif}.

The usual map of two strategy games is the plane of $T$ and $S$ at $R = 1$ and $P = 0$, with $T$ from 0 to 2 and $S$ from $-1$ to 1 (\cref{fig:games}).
On the star the choice $R = 1$ and $P = 0$ affects the results, because adding the same constant to every payoff raises the accumulated payoff of the hub $n$ times as much as the payoff of a leaf.
Multiplying every payoff by the same positive factor multiplies the slope at $w = 0$ by the same factor and leaves the classification of a game unchanged.
The map at $R = 1$ and $P = 0$ therefore covers every game with $P = 0$ and $R > 0$.
Shifting a game to $P = 0$ can change the classification, so the map does not cover games with $P \neq 0$.
The four quadrants of the map are the Prisoner's Dilemma ($T > 1$, $S < 0$), the Snowdrift game ($T > 1$, $S > 0$), the Stag Hunt game ($T < 1$, $S < 0$), and the Harmony game ($T < 1$, $S > 0$).
In the Prisoner's Dilemma defection is the better reply to a cooperator and to a defector.
In the Snowdrift game the better reply to each strategy is the opposite strategy.
In the Stag Hunt game the better reply to each strategy is the same strategy.
In the Harmony game cooperation is the better reply to a cooperator and to a defector.
In every quadrant except the Harmony quadrant there are games where selection favors a cooperator only at $\delta$ strictly between 0 and 1, for a cooperator under uniform initialization, at the hub, and at a leaf.
For a cooperator under uniform initialization and for a cooperator at the hub, the fraction of each quadrant where selection favors the cooperator only at $\delta$ strictly between 0 and 1 is largest in the Snowdrift quadrant (see Methods, \cref{sec:methods-graphs}).
Harmony games need no mixing, because every Harmony game has $R > T$ and $S > P$ and is favored under pure dB updating (\SI{}~\cref{cor:gamesdBsign}).
With $R = 1$ and $P = 0$ every donation game lies on the line $S + T = 1$ inside the Prisoner's Dilemma quadrant, and the donation games in which selection can favor a cooperator lie near the corner $(T, S) = (1, 0)$, where $b/c$ is large.

\subsection{At finite selection strength the advantage of a cooperator is small}\label{sec:finitew}

The cooperation window is a result to first order in $w$.
We computed exact fixation probabilities at finite selection strength for various population sizes, values of $\delta$, selection strengths, and benefit-to-cost ratios.
Our computations confirm the cooperation window and bound the advantage of a cooperator (\cref{fig:finitew}).
In our computational results, a cooperator under uniform initialization is favored over neutral only at $\delta$ close to 1 and at large benefit-to-cost ratios.
Where the cooperator is favored, the fixation probability exceeds the neutral fixation probability $\fix^0 = 1/N$ by at most a few percent of $\fix^0$ (\cref{fig:finitew}b).
The terms of second and higher order in $w$ work against the positive first-order term, so the advantage disappears as $w$ grows (\cref{fig:finitew}a).
At $N = 10$ the set of $\delta$ and benefit-to-cost ratios where a cooperator is favored over neutral becomes empty near $w = 10^{-3}$ or below for a cooperator under uniform initialization and for a cooperator at a leaf, and near $w = 10^{-2}$ for a cooperator at the hub.
Simulation results reproduce the exact fixation probabilities (see Methods, \cref{sec:methods-sim}).
When mutations occur at a small rate, the population alternates between all cooperators and all defectors, and the fraction of time spent with all cooperators barely exceeds one half (see \cref{fig:finitew}c and Methods, \cref{sec:methods-rare}).

\section{Discussion}\label{sec:discussion}

Mixing two updating rules can favor cooperation on a heterogeneous graph even when each rule alone fails.
On large stars the critical benefit-to-cost ratio for a cooperator under uniform initialization approaches $2t + 8 + 4/t$ (\cref{thm:scaling}).
Mixing dB and Bd updating favors cooperation on the star because dB steps supply hub-leaf assortment and Bd steps supply hub protection (\cref{sec:mechanism}).
The cooperation window is narrow in $\delta$ but does not shrink in $t$ (\cref{cor:window}).
The best $\delta$ has $t$ near $\sqrt{2}$.
A value of $t$ near $\sqrt{2}$ gives between one and two Bd steps per generation of $N$ time steps.
If each individual instead started Bd steps at a fixed rate, $t$ would grow in proportion to $N$.
For every fixed $b/c$ a large enough star would then fall outside the cooperation window (\cref{thm:scaling}).
Mixed updating therefore favors cooperation on a large star only when displacement by offspring is rare at the scale of the whole group.

On the star the cooperation window depends on three features of the model.
Firstly, each individual sums payoffs over all neighbors.
Averaged payoffs remove the cooperation window, in line with the known sensitivity of games on heterogeneous graphs to the payoff convention~\citep{santos2005scale,maciejewski2014evolutionary}.
Secondly, fitness acts at birth.
Under Death-birth updating with selection at death (Db), an individual dies with probability inversely proportional to fitness.
The offspring of a neighbor chosen uniformly at random then fills the vacated vertex.
Under Db updating the payoff of the hub protects the hub against death.
Every dead leaf is refilled by an offspring of the hub.
Pure Db updating therefore supplies assortment and hub protection without mixing.
On the star with $N = 100$, pure Db updating already favors a cooperator at the hub at a lower critical ratio than mixed updating at any $\delta$ (see Methods, \cref{sec:methods-payoff}).
Thirdly, pure dB updating is blind to the benefit on the star (\cref{thm:dB}).
We call a graph blind to benefits when pure dB updating is blind to the benefit on the graph.
In a complete bipartite graph the vertices are partitioned into two sets.
Every vertex is joined to every vertex of the other set.
Every complete bipartite graph is blind to benefits, because every competitor for a vacated vertex has the same neighbors and therefore receives the same benefit.
The star is the complete bipartite graph $K_{1,n}$.
Adding a single edge between two leaves lets the hub compete for the vertex of a dying leaf, so the graph is no longer blind to benefits.

The advantage of mixing is small.
The cooperation window requires benefit-to-cost ratios above $8 + 4\sqrt{2} \approx 13.7$, opens only in an interval of $\delta$ of width proportional to $1/N$, disappears at moderate selection strength, and raises fixation probabilities by at most a few percent (\cref{fig:finitew}).
Three questions remain open.
The first open question is which graphs other than the star allow mixed updating to favor cooperation.
The second open question is how to decide whether a graph outside the complete bipartite graphs is blind to benefits.
The third open question is whether, on some graph, the fixation probability of a cooperator under mixed updating exceeds the fixation probabilities under pure dB updating and under pure Bd updating by more than a few percent.

\section{Methods}\label{sec:methods}

\subsection{Exact solvers and closed forms}\label{sec:methods-exact}
Under weak selection the comparison with a neutral mutant and the comparison with a defector reduce to the signs of slopes at $w = 0$.
With $c = 1$ each slope is linear in $b$, so two evaluations of the slope determine the critical ratio $b^* = (b/c)^*$ exactly, and evaluations on each side of $b^*$ confirm the sign change.
We solve the first-step equations of the chain in two independent ways.
The first method solves the full linear system at once in standard double-precision arithmetic.
The second method eliminates the states one at a time in arithmetic whose precision grows with $n$.
The two methods agree for every placement, for a cooperator mutant and a defector mutant, and for every $N \leq 100$.
Numerical slopes at $w = 0$ are difference quotients of fixation probabilities computed by the second method at $w$ slightly above and slightly below 0.
The numerical slopes agree with difference quotients from the first method extrapolated to zero step size.
The closed forms of \SI{}~\cref{app:derivation} are derived with the computer algebra system \texttt{SymPy} by differentiating the first-step equations once in $w$ at $w = 0$.
The closed forms agree with numerical slopes over $N \in \{3, \ldots, 100\}$ (\SI{}~\cref{app:derivation}).

\subsection{Two strategy games}\label{sec:methods-graphs}
For a general two strategy game (\cref{sec:games}) the closed forms come from the same \texttt{SymPy} derivation, with the first-order term of the fixation probability taken to be a cubic polynomial in the number of cooperating leaves instead of a quadratic polynomial (\SI{}~\cref{app:quadratic,app:games}).
The closed forms agree with the numerical slopes (\SI{}~\cref{app:games}).
The quadrant fractions of \cref{sec:games} come from the closed forms, evaluated on a fine grid of games and of $\delta$.
At $N = 100$, selection favors a cooperator under uniform initialization only at $\delta$ strictly between 0 and 1 in 1.2\% of the Prisoner's Dilemma quadrant, 12.1\% of the Snowdrift quadrant, and 8.1\% of the Stag Hunt quadrant.
For a cooperator at the hub the three fractions are 2.2\%, 7.7\%, and 1.9\%.
High-precision arithmetic keeps the closed forms accurate at large $N$.

\subsection{Payoff conventions and selection at death}\label{sec:methods-payoff}
With averaged payoffs each individual divides the accumulated payoff by the number of neighbors.
With averaged payoffs the slope of $\fix_C$ at $w = 0$ is nonpositive at every $\delta$ and every placement, for every population size and every benefit-to-cost ratio we tested.
The loss of the cooperation window under averaged payoffs is therefore a numerical result without a symbolic proof.
The fitness $1 - w + w\pi$ equals $1 - w$ times the fitness $1 + w'\pi$ with $w' \coloneqq w/(1 - w)$, so the two fitness maps give the same update probabilities and the same slope at $w = 0$.
On the star with $N = 100$, pure Db updating favors a cooperator at the hub above the critical ratio $\ledger{DS-star-Db-hub}$.

\subsection{Rare mutations}\label{sec:methods-rare}
Under rare mutations the population alternates between the all cooperator state and the all defector state.
Mutations arise at the same total rate in the two states, so the long run fraction of time in the all cooperator state is $\eta_C = \bar\fix_C/(\bar\fix_C + \bar\fix_D)$.
The averages $\bar\fix_C$ and $\bar\fix_D$ are the fixation probabilities of one cooperator and of one defector, averaged over the vertex of origin of the mutant.
Under uniform initialization the hub has weight $1/N$ and the leaves have total weight $n/N$.
Under temperature initialization each mutant arises at the vertex where the next neutral birth places an offspring.
Under temperature initialization the hub has weight $[\delta + (1 - \delta)n]/N$ and the leaves have total weight $[\delta n + (1 - \delta)]/N$.

\subsection{Formal verification}\label{sec:methods-lean}
The formal statements of the main text and of the \SI{} are checked by computer in the Lean proof assistant with the \texttt{Mathlib} library of formalized mathematics (code repository, \texttt{lean/}), except \cref{cor:minratio}, \cref{prop:mechanism}, and the values of the exposures in \cref{lem:exposures}.
The branch probabilities are the probabilities that the next change of state adds a cooperator or removes a cooperator.
The Lean development defines the one-step transition probabilities of the chain for the donation game and for a general two strategy game.
The development derives the derivatives of the branch probabilities at $w = 0$ from the transition probabilities.
The differentiated first-step equations have a unique solution, and the closed forms solve the differentiated first-step equations.
The development then proves the statements about the signs of the slopes and about the limits as $N \to \infty$ at fixed $t$.
The development takes two standard facts as assumptions without a computer-checked proof.
The two hypotheses are the first-step equations of the chain for the fixation probabilities and the differentiability of the fixation probabilities in $w$ at $w = 0$.
Every computer-checked theorem depends only on the standard axioms of Lean.
\Cref{prop:mechanism} and the values of the exposures in \cref{lem:exposures} concern the limit process, and the limit process is not constructed in Lean.
Lean checks the limit of $N$ times the exact slope under uniform initialization against \cref{eq:mechanism} with the exposures of \cref{lem:exposures}.
\Cref{cor:minratio} is not formalized, because the lower bound on the critical ratio over all $\delta$ needs an estimate uniform in $t$.
The \SI{} lists the Lean files of each statement (\SI{}~\cref{sec:lean}).

\subsection{Individual-based simulation}\label{sec:methods-sim}
An individual-based simulator tracks every individual and does not use the transition probabilities of the chain.
The simulations use $10^5$ to $10^6$ runs for each combination of parameters and cover the hub and a leaf as starting vertices, a cooperator mutant and a defector mutant, and $N$ up to 50.
The simulated fixation probabilities agree with the exact fixation probabilities.

\subsection{Validation}\label{sec:methods-validation}
We compare the chain with published exact formulas.
The comparisons cover neutral evolution and constant selection under mixed updating on the star~\citep{brewster2025mixedjournal}, constant selection under pure Bd updating~\citep{broom2008analysis}, constant selection under pure dB updating with uniform initialization, and the Hawk-Dove game (a game of the Snowdrift type) with averaged payoffs~\citep{broom2010evolutionary}.
Under neutral evolution uniform initialization gives $1/N$ at every $\delta$, and the expected change of the martingale $\phi$ is zero in every state.

{\small

\hfill\\
\noindent\textbf{Artificial Intelligence (AI) usage statement.}
We used the artificial intelligence (AI) tools ChatGPT (OpenAI models GPT-6 Sol, GPT-6 Astra, and GPT-6.2 Astra), Claude (Anthropic models Claude Fable 5.2 and Claude Opus 5.5), and Antigravity (Google model Gemini 4 Neon).
The AI tools helped with writing and editing the text, with the code for the computations and the figures, with the Lean proofs, and with checking the mathematical derivations.
We did substantial work on the exposition and the design, chose the directions of the research, and checked all results.
We reviewed all output of the AI tools and take full responsibility for the results of the paper. \\

\noindent\textbf{Code availability.}
All simulations were performed in \texttt{Python}.
All numerical calculations were performed using \texttt{Python}.
All figures were produced in part using \texttt{Python}.
Our code is available at the following web address: \url{https://github.com/davidb2/mixed-star/}. \\

\noindent
{\bf Acknowledgments.} \\
We thank Martin Nowak for helpful comments.
D.A.B. was supported by a Harvard Graduate School of Arts and Sciences Prize Fellowship.
\\

\noindent
{\bf Author contributions.}\\
D.A.B. conceived the study, performed the analysis, and wrote the manuscript. \\

\noindent
{\bf Competing interests.}\\
The author declares no competing interests.\\

}

\clearpage
\begingroup
\singlespacing
\captionsetup{font=small}
\newgeometry{left=1.4cm,right=1.4cm,top=1.6cm,bottom=1.8cm}

\begin{figure}[p]\centering
\includegraphics[width=\textwidth]{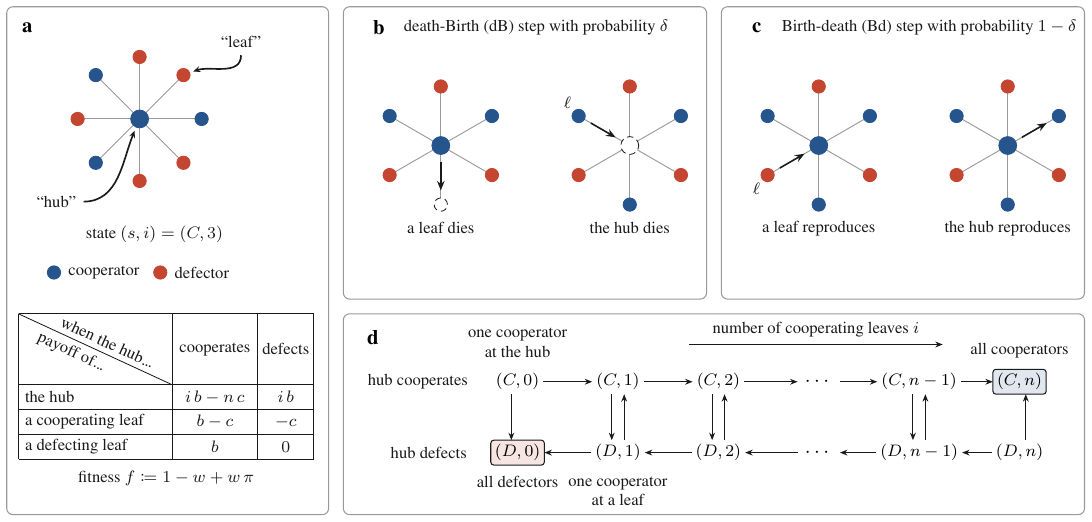}
\caption[The star and the $\delta$-mixed updating rule]{\textbf{The star and the $\delta$-mixed updating rule.}
\textbf{a,} A star with one hub and $n \coloneqq N - 1$ leaves.
Blue vertices are cooperators and red vertices are defectors.
The state $(s, i)$ consists of the strategy $s$ of the hub and the number $i$ of cooperating leaves.
In the donation game a cooperator pays a cost $c$ for each neighbor and each neighbor receives a benefit $b$.
Payoffs $\pi$ are summed over neighbors, and fitness is $f \coloneqq 1 - w + w\pi$ with selection strength $w$.
The table gives the payoff of the hub, of a cooperating leaf, and of a defecting leaf when the hub cooperates and when the hub defects.
\textbf{b,} With probability $\delta$ a time step is a death-Birth step.
A dashed circle marks the vertex of the dead individual.
Each individual dies with probability $1/N$.
A dead leaf is replaced by an offspring of the hub.
A dead hub is replaced by an offspring of leaf $\ell$ with probability $f_\ell / \sum_{k \neq h} f_k$, where $h$ denotes the hub and the sum runs over the $n$ leaves.
\textbf{c,} With probability $1 - \delta$ a time step is a Birth-death step.
An individual reproduces with probability proportional to fitness among all $N$ individuals.
The offspring of a leaf replaces the hub, and the offspring of the hub replaces one of the $n$ leaves chosen uniformly at random.
In \textbf{b} and \textbf{c} each arrow points from the parent to the replaced individual.
\textbf{d,} Fixation probabilities are the unique solution to a chain on the $2N$ states $(s, i)$.
From $(C, i)$ the process moves to $(C, i+1)$ or to $(D, i)$, and from $(D, i)$ the process moves to $(C, i)$ or to $(D, i-1)$.
The states $(C, n)$ and $(D, 0)$ are absorbing and are shaded in the color of the strategy that fixes.
A single cooperator starts in state $(C, 0)$ when placed at the hub and in state $(D, 1)$ when placed at a leaf.}
\label{fig:model}
\end{figure}
\clearpage

\begin{figure}[p]\centering
\includegraphics[width=\textwidth]{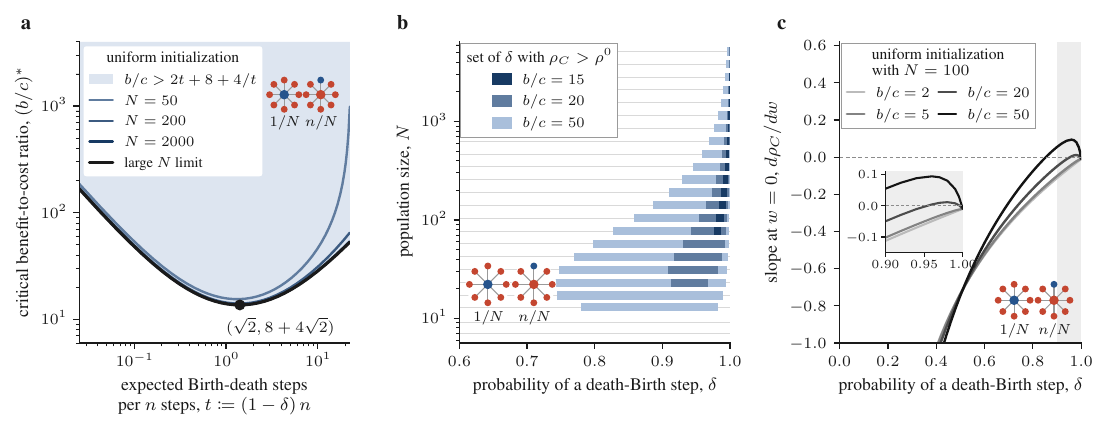}
\caption[The cooperation window in $\delta$ under uniform initialization]{\textbf{The cooperation window in $\delta$ under uniform initialization.}
Under uniform initialization the single cooperator starts at each vertex with probability $1/N$.
In each panel the two inset stars show the two starting states, one cooperator (blue) at the hub with probability $1/N$ and one cooperator at a leaf with probability $n/N$, among defectors (red).
A cooperator is favored over neutral when $\fix_C > \fix^0$, where $\fix_C$ is the fixation probability of the cooperator and $\fix^0 = 1/N$ is the neutral fixation probability.
Under weak selection $\fix_C > \fix^0$ holds exactly when the slope $d\fix_C/dw$ at $w = 0$ is positive.
The comparison with a defector gives the same sign under uniform initialization (\cref{thm:antisym}).
\textbf{a,} Critical benefit-to-cost ratio against $t \coloneqq (1-\delta)n$ for $N = 50$, 200, and 2000, from the exact closed forms.
Each exact curve rises without bound where the favorable range of $t$ ends.
The black curve is the large $N$ limit $2t + 8 + 4/t$, with minimum $b/c = 8 + 4\sqrt{2}$ at $t = \sqrt{2}$ (dot).
The shaded region $b/c > 2t + 8 + 4/t$ is favored in the large $N$ limit.
\textbf{b,} For each population size $N$, the exact set of $\delta$ with a positive slope $d\fix_C/dw$ at $w = 0$, at $b/c = 15$, 20, and 50 (\SI{}~\cref{thm:exactunif}).
No interval exists for $N < \ledger{B6-minN-uniform}$ at any $b/c$.
As $N$ grows the intervals move toward $\delta = 1$ and their width shrinks in proportion to $1/N$.
\textbf{c,} Slope $d\fix_C/dw$ at $w = 0$ against $\delta$ at $N = 100$ with $c = 1$, for $b/c = 2$, 5, 20, and 50.
The inset enlarges the shaded range $0.9 \leq \delta \leq 1$.
The slope is negative at $\delta = 0$ and at $\delta = 1$ for every $b/c$, and positive only on an interval near $\delta = 1 - \sqrt{2}/n$ when $b/c$ is large enough.}
\label{fig:window}
\end{figure}
\clearpage

\begin{figure}[p]\centering
\includegraphics[width=0.88\textwidth]{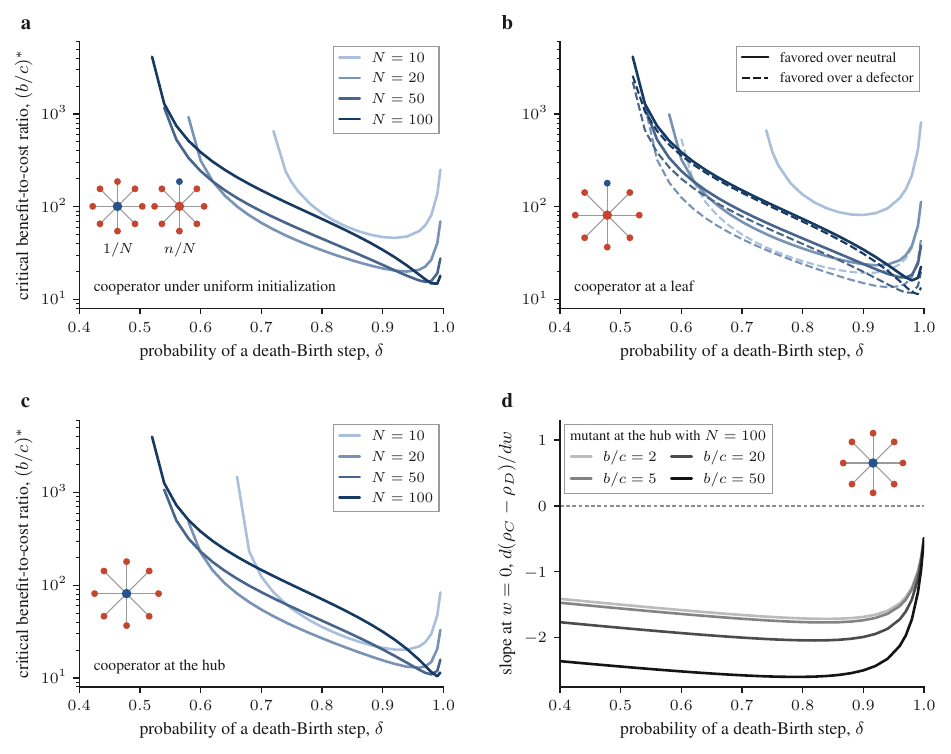}
\caption[The starting vertex of the mutant determines the critical benefit-to-cost ratio and the comparison with a defector]{\textbf{The starting vertex of the mutant determines the critical benefit-to-cost ratio and the comparison with a defector.}
The inset star in each panel shows where the single cooperator (blue) starts among defectors (red).
In \textbf{a} the two stars show the two starting states of uniform initialization.
The cooperator starts at the hub with probability $1/N$ and at a leaf with probability $n/N$.
\textbf{a,} Critical benefit-to-cost ratio $(b/c)^*$ for one cooperator under uniform initialization compared with neutral, against the probability $\delta$ of a death-Birth step, for $N = 10$, 20, 50, and 100.
Each curve rises without bound where the favorable range of $\delta$ ends.
Under uniform initialization the comparison with neutral and the comparison with a defector agree to first order in $w$ (\cref{thm:antisym}), so one curve per $N$ is shown.
\textbf{b,} The same for one cooperator at a leaf, with the colors of \textbf{a}.
Solid curves compare the cooperator with neutral.
Dashed curves show the comparison with a defector, where a single defector starts at a leaf of a star of cooperators.
\textbf{c,} The same for one cooperator at the hub.
Panel \textbf{c} has no curve for the comparison with a defector, because a cooperator at the hub is never favored over a defector (\textbf{d}, \SI{}~\cref{thm:hubK2}).
\textbf{d,} Slope of $\fix_C - \fix_D$ in $w$ at $w = 0$ for a single cooperator at the hub and a single defector at the hub, at $N = 100$ with $c = 1$.
The plot shows $0.4 \leq \delta \leq 1$.
The slope is negative at every $\delta$ and every $b/c$ (\SI{}~\cref{thm:hubK2}).}
\label{fig:placement}
\end{figure}
\clearpage

\begin{figure}[p]\centering
\includegraphics[width=0.8\textwidth]{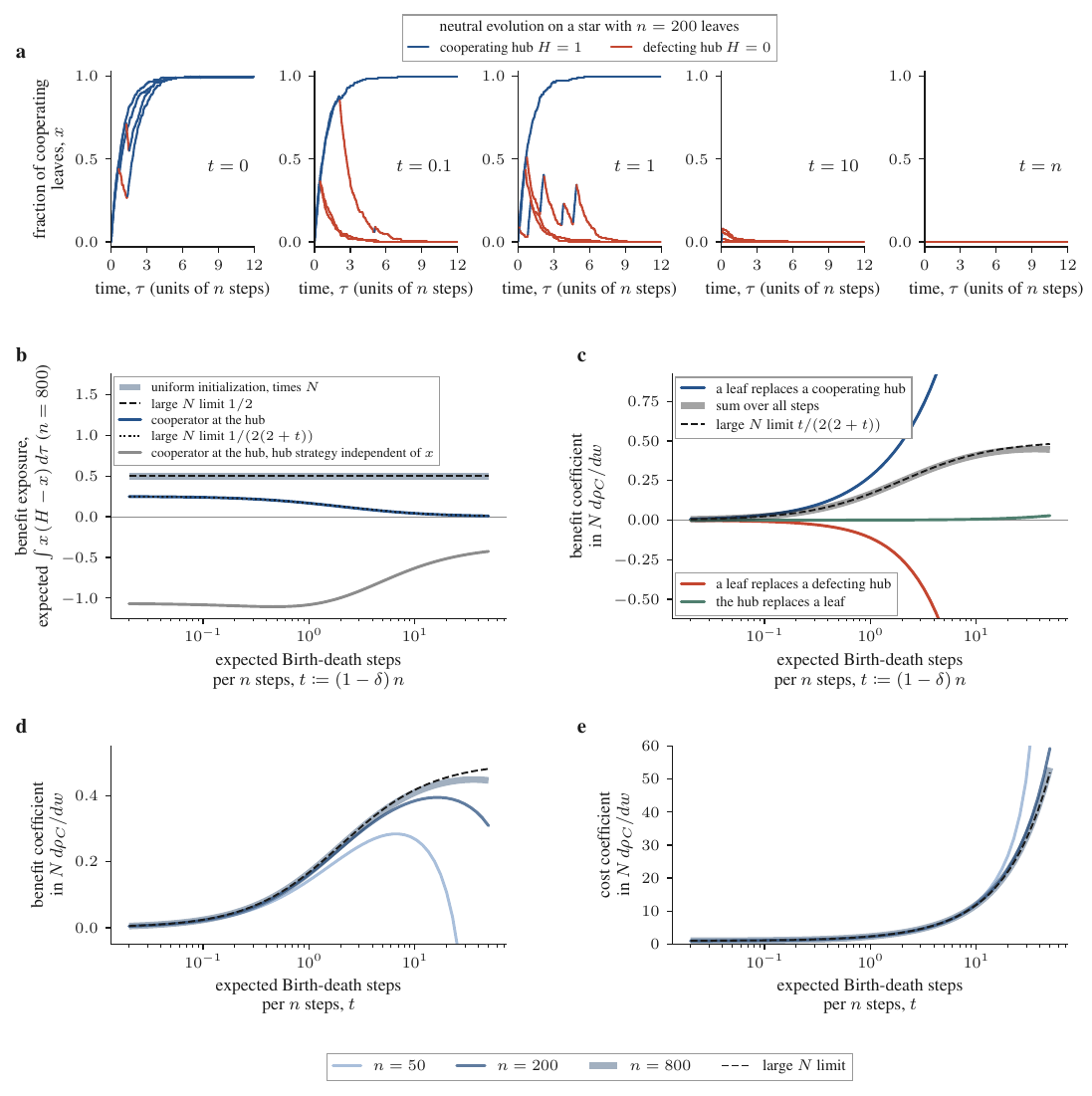}
\caption[Hub-leaf assortment from death-Birth steps and hub protection from Birth-death steps]{\textbf{Hub-leaf assortment from death-Birth steps and hub protection from Birth-death steps.}
Each time step is death-Birth with probability $\delta$ and Birth-death with probability $1 - \delta$, and $t \coloneqq (1 - \delta)n$ is the expected number of Birth-death steps per $n$ steps.
The variable $x$ is the fraction of cooperating leaves, the variable $H$ is 1 when the hub cooperates and 0 when the hub defects, and time $\tau$ is counted in units of $n$ steps.
\textbf{a,} Four sample paths under neutral evolution ($w = 0$) on a star with $n = 200$ leaves, from one cooperator at the hub, at $t = 0$, 0.1, 1, 10, and $n$.
After a cooperator at a leaf takes the hub, the process continues as on the plotted paths.
The value $t = 0$ is pure death-Birth updating, and the value $t = n$ is pure Birth-death updating.
At $t = n$ a leaf replaces the cooperating hub within the first steps, so every path ends at $x = 0$ with all defectors.
After fixation each path continues at $x = 1$ or $x = 0$, and the five plots share one time axis.
Blue segments mark a cooperating hub and red segments mark a defecting hub.
Refills of vacated leaves in death-Birth steps move $x$ toward $H$ at rate 1 per unit of $\tau$, and the hub is replaced at rate $1 + t$.
\textbf{b,} The benefit exposure $K_b$ is $N$ times the expected integral of $x(H - x)$ over the neutral path under uniform initialization, on a star with $n = 800$ leaves (light band).
The dashed line is the large $N$ limit $1/2$.
The blue curve is the expected integral from one cooperator at the hub, and the dotted curve is the large $N$ limit $1/(2(2 + t))$ of the blue curve.
The large $N$ limit from the hub equals half the neutral fixation probability $1/(2 + t)$ from the hub.
The gray curve replaces the expected value of $xH$ by the product of the expected values of $x$ and $H$, from one cooperator at the hub.
The gray curve is negative, so the positive integral comes from the correlation between the strategy of the hub and the fraction of cooperating leaves.
Only $n = 800$ is drawn, because the integrals for $n = 50$ and $n = 200$ differ from the integrals for $n = 800$ by less than $0.03$.
\textbf{c,} The coefficient of $b$ in $N\,d\fix_C/dw$ at $w = 0$ under uniform initialization on a star with $n = 800$ leaves, split by the kind of step where fitness acts.
The blue curve is Birth-death steps in which a leaf replaces a cooperating hub.
The red curve is Birth-death steps in which a leaf replaces a defecting hub.
The green curve is Birth-death steps in which the hub replaces a leaf.
The gray band is the sum over all steps, and the dashed curve is the large $N$ limit of the sum.
In death-Birth steps the coefficient of $b$ is 0.
\textbf{d,} The benefit coefficient (the coefficient of $b$) and \textbf{e,} the cost coefficient (the coefficient of $-c$) of $N\,d\fix_C/dw$ at $w = 0$ under uniform initialization, for stars with $n = 50$, 200, and 800 leaves.
The dashed curves are the large $N$ limits $t/(2(2 + t))$ and $(t^2 + 4t + 2)/(2 + t)$.
The curves for $n = 50$ leave the plotted range as $t$ approaches $n$.
The ratio of the cost coefficient (\textbf{e}) to the benefit coefficient (\textbf{d}) is the critical ratio $(b/c)^*$ of \cref{fig:window}a.
The critical ratio is the value of $b/c$ above which the cooperator is favored.
The ratio of the two large $N$ limits is $2t + 8 + 4/t$.}
\label{fig:mechanism}
\end{figure}
\clearpage

\begin{figure}[p]\centering
\includegraphics[width=\textwidth]{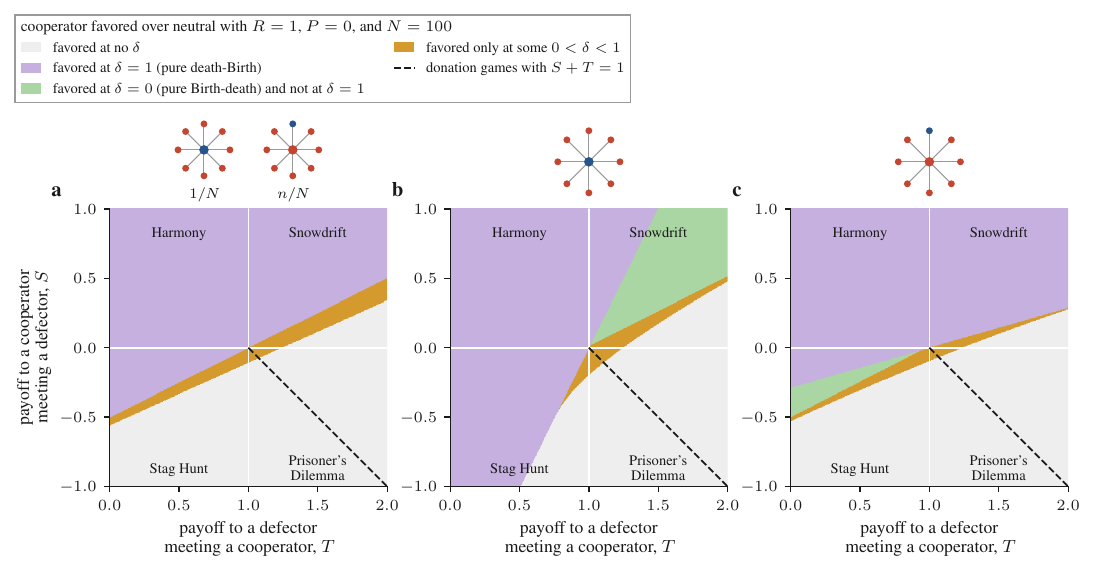}
\caption[Mixing favors cooperation in part of every social dilemma]{\textbf{Mixing favors cooperation in part of every social dilemma.}
Two strategy games on the star with $R = 1$ and $P = 0$.
The payoff $R$ goes to a cooperator meeting a cooperator, the payoff $S$ to a cooperator meeting a defector, the payoff $T$ to a defector meeting a cooperator, and the payoff $P$ to a defector meeting a defector.
Each game is classified by whether weak selection favors the cooperator over neutral at $\delta = 0$, at $\delta = 1$, and at $\delta$ between 0 and 1 (\SI{}~\cref{app:games}).
Purple marks games in which the cooperator is favored at $\delta = 1$.
Green marks games in which the cooperator is favored at $\delta = 0$ and not at $\delta = 1$.
Orange marks games in which the cooperator is favored only at some $\delta$ strictly between 0 and 1.
Gray marks games in which the cooperator is favored at no $\delta$.
The dashed line marks the donation games, $S + T = 1$ with $T > 1$.
Panels \textbf{a} to \textbf{c} use the same scale for $T$ and $S$.
White lines separate the Prisoner's Dilemma ($T > 1$ and $S < 0$), Snowdrift ($T > 1$ and $S > 0$), Stag Hunt ($T < 1$ and $S < 0$), and Harmony ($T < 1$ and $S > 0$).
The star above each map shows where the single cooperator starts.
\textbf{a,} One cooperator under uniform initialization with $N = 100$.
\textbf{b,} One cooperator at the hub with $N = 100$.
\textbf{c,} One cooperator at a leaf with $N = 100$.}
\label{fig:games}
\end{figure}
\clearpage

\begin{figure}[p]\centering
\includegraphics[width=0.88\textwidth]{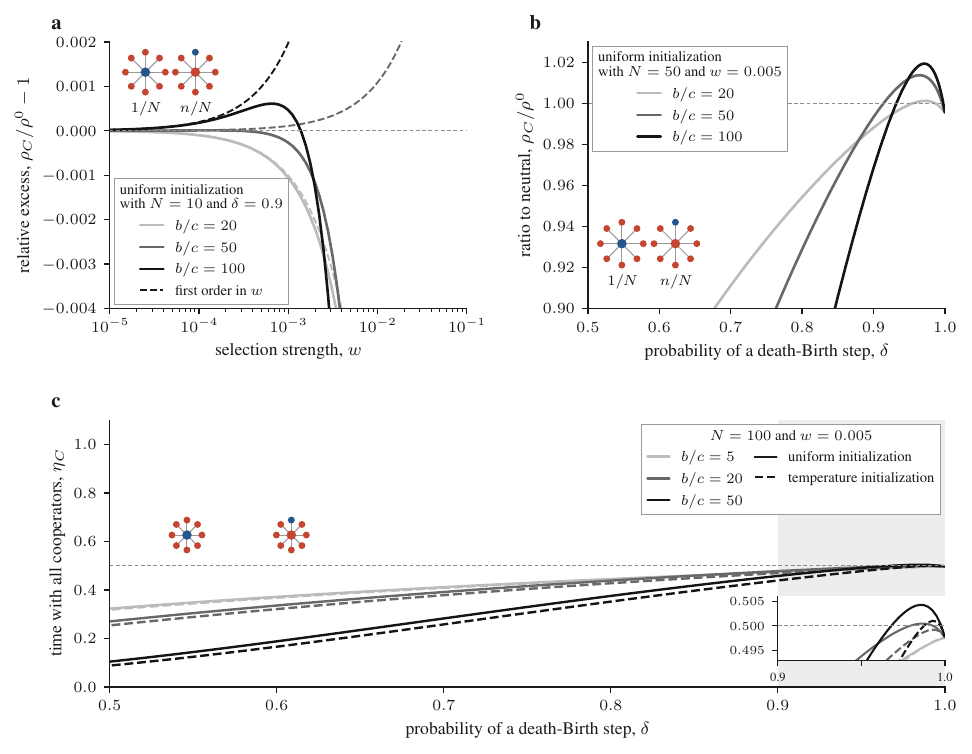}
\caption[At finite selection strength the advantage is small]{\textbf{At finite selection strength the advantage is small.}
In \textbf{a} and \textbf{b} the two inset stars show the two starting states of uniform initialization, one cooperator (blue) at the hub with probability $1/N$ and one cooperator at a leaf with probability $n/N$, among defectors (red).
In \textbf{c} the two stars show the cooperator starting at the hub and the cooperator starting at a leaf.
Uniform initialization and temperature initialization give the two starting states different weights.
\textbf{a,} Relative excess $\fix_C/\fix^0 - 1$ of the fixation probability of one cooperator under uniform initialization over the neutral value $\fix^0 = 1/N$, against the selection strength $w$, at $N = 10$ and $\delta = 0.9$ with $c = 1$.
Dashed curves show the first-order prediction $w \, (d\fix_C/dw) / \fix^0$.
At $b/c = 50$ and $b/c = 100$ the benefit-to-cost ratio exceeds the critical ratio $47.1$ under weak selection.
The terms of second and higher order in $w$ remove the advantage when $w$ exceeds about $2.5 \times 10^{-4}$ at $b/c = 50$ and about $1.3 \times 10^{-3}$ at $b/c = 100$.
At $b/c = 20$ the benefit-to-cost ratio lies below the critical ratio, so the excess is negative at every $w$.
\textbf{b,} The ratio $\fix_C/\fix^0$ against $\delta$ at $w = 0.005$ and $N = 50$ for a cooperator under uniform initialization.
The ratio exceeds 1 on an interval of $\delta$ near 1 for each $b/c$ and stays below $1.02$.
\textbf{c,} Long run fraction $\eta_C$ of time in the all cooperator state under rare mutations at $N = 100$ and $w = 0.005$.
Solid curves use uniform initialization, so each new mutant arises at each vertex with probability $1/N$.
Dashed curves use temperature initialization, so each new mutant arises at the vertex where the next neutral birth places an offspring.
Temperature initialization places the mutant at the hub more often than uniform initialization does.
The neutral value is $1/2$ at every $\delta$.
The inset enlarges the shaded range $0.9 \leq \delta \leq 1$, where $\eta_C$ exceeds $1/2$ for $b/c = 20$ and $b/c = 50$ under uniform initialization and for $b/c = 50$ under temperature initialization.}
\label{fig:finitew}
\end{figure}

\clearpage
\endgroup
\restoregeometry

\clearpage
\setcounter{section}{0}
\setcounter{theorem}{0}
\setcounter{equation}{0}
\setcounter{figure}{0}
\setcounter{table}{0}

\renewcommand{\thesection}{S\arabic{section}}
\renewcommand{\thefigure}{S\arabic{figure}}
\renewcommand{\thetable}{S\arabic{table}}
\renewcommand{\thetheorem}{S\arabic{theorem}}
\numberwithin{equation}{section}
\renewcommand{\theequation}{S\arabic{section}.\arabic{equation}}
\crefname{section}{Section}{Sections}
\Crefname{section}{Section}{Sections}
\titleformat{\section}{\sffamily \fontsize{12}{12}\bfseries}{\thesection}{1em}{}
\makeatletter
\renewcommand*\l@section[2]{\@dottedtocline{1}{0em}{2.8em}{\bfseries #1}{#2}}
\renewcommand*\l@subsection{\@dottedtocline{2}{2.8em}{3.4em}}
\makeatother

\renewcommand{\theHsection}{SI.\arabic{section}}
\renewcommand{\theHtheorem}{SI.\arabic{theorem}}
\renewcommand{\theHequation}{SI.\arabic{section}.\arabic{equation}}
\renewcommand{\theHfigure}{SI.\arabic{figure}}
\renewcommand{\theHtable}{SI.\arabic{table}}
\addtocontents{toc}{\protect\setcounter{tocdepth}{3}}
\begin{center}
\bfseries\sffamily \Large Supplementary information for\\ ``Mixed updating unlocks cooperation on star graphs''\\[1.2em]
{\large David A. Brewster}
\end{center}
\vspace{1em}
\onehalfspacing
\tableofcontents
\clearpage

\section{Exact weak selection slopes on the star}\label{app:derivation}
\noindent The following conventions hold throughout.
The graph is the star $S_N$ with one hub and $n \coloneqq N-1$ leaves.
The game is the donation game with benefit $b$ and cost $c$, where $b > c > 0$.
We use accumulated payoffs (payoffs summed over neighbors) and fitness $f \coloneqq 1 - w + w\pi$.
The star has no self-loops, and payoffs are computed from the configuration before the update.
Each step is a death-Birth (dB) step with probability $\delta$ and a Birth-death (Bd) step otherwise.
Selection acts on birth only.
We write $\varepsilon \coloneqq 1 - \delta$ and $t \coloneqq \varepsilon n$.
A state is a pair $(s, i)$, where $s$ is the strategy of the hub and $i$ is the number of cooperating leaves.
The function $h(s, i)$ is the fixation probability of cooperators starting from state $(s, i)$, so $h(C, n) = 1$ and $h(D, 0) = 0$.
A cooperator is favored over neutral when the fixation probability of the cooperator exceeds the neutral fixation probability from the same starting vertex at the same $\delta$.
A cooperator is favored over a defector when the fixation probability of the cooperator exceeds the fixation probability of a single defector starting from the same class of vertex.
The closed forms for the slopes in \cref{app:slopes} are verified against independent high-precision numerics to a relative error of $1.3 \times 10^{-14}$ over 1680 parameter combinations with $N \in \{3, \ldots, 100\}$ (see main-text Methods, \cref{sec:methods-exact}).
The coefficient identities of Theorem~\ref{thm:exact} are verified symbolically against the closed forms of \cref{app:slopes}.

From $(C, i)$ the only two changes are to $(C, i+1)$ and to $(D, i)$.
From $(D, i)$ the only two changes are to $(C, i)$ and to $(D, i-1)$.
We ignore the steps in which the state does not change.
We write $\alpha_i$ for the probability of the change from $(C, i)$ to $(C, i+1)$, conditional on a change out of $(C, i)$.
We write $p_i$ for the probability of the change from $(D, i)$ to $(C, i)$, conditional on a change out of $(D, i)$.
We call $\alpha_i$ and $p_i$ the branch probabilities.
Then
\begin{align}
h(C, i) &= \alpha_i\, h(C, i+1) + (1 - \alpha_i)\, h(D, i), & h(C, n) &= 1,\\
h(D, i) &= p_i\, h(C, i) + (1 - p_i)\, h(D, i-1), & h(D, 0) &= 0.
\end{align}

\subsection{Neutral branch probabilities are the same in every state}\label{app:branch}
With $w = 0$ every fitness is 1 and the total fitness is $N$.
With $u \coloneqq (1-\delta)/n + \delta$ and $v \coloneqq (1-\delta) + \delta/n$, the four one-step probabilities are
\begin{align}
(C,i) \to (C,i+1)&: \tfrac{(n-i)\,u}{N}, & (C,i) \to (D,i)&: \tfrac{(n-i)\,v}{N},\\
(D,i) \to (C,i)&: \tfrac{i\,v}{N}, & (D,i) \to (D,i-1)&: \tfrac{i\,u}{N}.
\end{align}
The factor $(n-i)$ multiplies the probabilities of the two changes out of $(C, i)$, and the factor $i$ multiplies the probabilities of the two changes out of $(D, i)$.
Dividing by the total probability of a change removes the factor $(n-i)$ from $\alpha_i$ and the factor $i$ from $p_i$, leaving
\begin{equation}
\alpha_i = \frac{u}{u+v} = \theta,
\qquad p_i = \frac{v}{u+v} = 1 - \theta,
\qquad \theta \coloneqq \frac{1 + \delta(n-1)}{n+1},
\end{equation}
with no dependence on $i$.
The independence of $\alpha_i$ and $p_i$ from $i$ is special to the star and makes the rest of the calculation elementary.

\subsection{Neutral fixation probabilities from every state}\label{app:neutral}
Put $B \coloneqq [1 - \delta + \delta n]/[(1-\delta)n + \delta]$ and define $\phi(C, i) \coloneqq i + B$ and $\phi(D, i) \coloneqq i$.
A one-line check with the probabilities above shows $\phi$ has zero expected change at every transient state, so $\phi$ is a martingale.
The martingale $\phi$ is bounded, and the process reaches an absorbing state with probability one.
By the optional stopping theorem, the expected value of a bounded martingale at absorption equals the starting value of the martingale.
Applied to $\phi$, the optional stopping theorem gives at every state
\begin{equation}
h^0(C, i) = \frac{i + B}{n + B}, \qquad h^0(D, i) = \frac{i}{n + B}.
\label{eq:neutral}
\end{equation}
The two single-mutant cases $h^0(C, 0)$ and $h^0(D, 1)$ are the known neutral star formulas~\citep{brewster2025mixedjournal}, and \cref{eq:neutral} extends those formulas to every state.
The slope calculation in \cref{app:quadratic} needs two differences of neutral fixation probabilities, and the two differences equal one constant,
\begin{equation}
h^0(C, i+1) - h^0(D, i) \;=\; h^0(C, i) - h^0(D, i-1) \;=\; K, \qquad K \coloneqq \frac{1 + B}{n + B}.
\end{equation}

\subsection{The weak selection slope is quadratic in the number of cooperating leaves}\label{app:quadratic}
Let $x_i$ and $y_i$ be the derivatives of $h(C, i)$ and $h(D, i)$ in $w$ at $w = 0$.
Differentiating the two recursions and using the constant branch probabilities and the neutral fixation probabilities above gives
\begin{align}
x_i &= \theta\, x_{i+1} + (1-\theta)\, y_i + K \alpha_i', & x_n &= 0,\\
y_i &= (1-\theta)\, x_i + \theta\, y_{i-1} + K p_i', & y_0 &= 0,
\end{align}
where $\alpha_i'$ and $p_i'$ are the $w$-derivatives of the branch probabilities at $w = 0$.
The derivatives $\alpha_i'$ and $p_i'$ are linear in $i$ over the common denominator $n(n+1)^2$ (the derivation from the transition kernel takes one line of algebra and is spelled out in \texttt{src/mixedstar/theory.py} in the code repository accompanying this paper).
Eliminating $y$ and using $1 - (1-\theta)^2 + \theta^2 = 2\theta$ leaves a second difference equation with a forcing term linear in $i$,
\begin{equation}
x_{i+1} - 2 x_i + x_{i-1} = -\frac{(1-\theta) K p_i' + K \alpha_i' - \theta K \alpha_{i-1}'}{\theta},
\end{equation}
so $x_i$ is a polynomial of degree at most three in $i$.
The symbolic derivation shows the cubic coefficient is identically 0 for this forcing, so $x_i$ is a quadratic in $i$.
The two conditions $x_n = 0$ and $x_0 = K\alpha_0' + \theta x_1$ determine the free coefficients of the quadratic.
No products of matrices and no unrolled recursions remain.

\subsection{Slopes for a single cooperator and a single defector}\label{app:slopes}
Reading off the coefficients of the quadratic and substituting back gives closed forms for the slope of every fixation probability at $w = 0$.
Write $\varepsilon \coloneqq 1 - \delta$ and $Q \coloneqq \varepsilon (n-1)^2 + 2n$.
For a cooperator at the hub, define the polynomials
\begin{align}
U_{\mathrm{hub}} &\coloneqq \varepsilon\, n^2 (n^2 - 4n - 1) - 2\varepsilon^2 n^2 (n-1)^2, \label{eq:Ahub}\\
V_{\mathrm{hub}} &\coloneqq 2n^2(n-1) + \varepsilon\, n (6n^3 - 9n^2 + 10n - 3) \notag\\
&\quad + \varepsilon^2 (n-1)^2 (2n^3 - 5n^2 + 6n - 1) - \varepsilon^3 (n-1)^5. \label{eq:Chub}
\end{align}
The slope for a cooperator at the hub is
\begin{equation}
\frac{d\fix_C^{\mathrm{hub}}}{dw}\Big|_{w=0} = \frac{b\,U_{\mathrm{hub}} - c\,V_{\mathrm{hub}}}{2(n+1)\,Q^2}.
\label{eq:slopehub}
\end{equation}
For a cooperator at a leaf, define the polynomials
\begin{align}
U_{\mathrm{leaf}} &\coloneqq \varepsilon\, n^3 (n^2 - 8n + 3) + \varepsilon^2 n^2 (n-1)(n-2)(n^2 - 6n + 1) - 2\varepsilon^3 n^2 (n-1)^3 (n-2),\\
V_{\mathrm{leaf}} &\coloneqq 6n^3(n-1) + \varepsilon\, n^2 (2n-1)(7n^2 - 16n + 13) + \varepsilon^2 n (n-1)(2n^2 - 4n + 1)(5n^2 - 10n + 9) \notag\\
&\quad + 2\varepsilon^3 (n-1)^3 (n^4 - 6n^3 + 11n^2 - 8n + 1) - \varepsilon^4 (n-1)^6 (n-2).
\end{align}
The slope for a cooperator at a leaf is
\begin{equation}
\frac{d\fix_C^{\mathrm{leaf}}}{dw}\Big|_{w=0} = \frac{b\,U_{\mathrm{leaf}} - c\,V_{\mathrm{leaf}}}{2n(n+1)\,[n - \varepsilon(n-1)]\,Q^2}.
\end{equation}
The defector slopes follow from $\fix_D^{\mathrm{hub}} = 1 - h(D, n)$ and $\fix_D^{\mathrm{leaf}} = 1 - h(C, n-1)$.
For a defector at the hub, define the polynomials
\begin{align}
\tilde U &\coloneqq \varepsilon\, n^2 (n^2 + 4n - 1) + 2\varepsilon^2 n^2 (n-1)^2,\\
\tilde V &\coloneqq 2n^2(n-1) + \varepsilon\, n (4n^3 - 9n^2 + 12n - 3) + \varepsilon^2 (n-1)^2 (2n^3 - 5n^2 + 6n - 1) - \varepsilon^3 (n-1)^5.
\end{align}
The slope for a defector at the hub is
\begin{equation}
\frac{d\fix_D^{\mathrm{hub}}}{dw}\Big|_{w=0} = \frac{b\,\tilde U + c\,\tilde V}{2(n+1)\,Q^2}.
\end{equation}
For a defector at a leaf, define the polynomials
\begin{align}
\tilde U_{\mathrm{leaf}} &\coloneqq \varepsilon\, n^3 (3n^2 - 8n + 1) + \varepsilon^2 n^3 (n-1)(n^2 - 10n + 13) - 2\varepsilon^3 n^2 (n-1)^3 (n-2),\\
\tilde V_{\mathrm{leaf}} &\coloneqq 6n^3(n-1) + \varepsilon\, n^2 (16n^3 - 39n^2 + 40n - 13) + \varepsilon^2 n (n-1)(10n^4 - 42n^3 + 63n^2 - 44n + 9) \notag\\
&\quad + 2\varepsilon^3 (n-1)^3 (n^4 - 6n^3 + 11n^2 - 8n + 1) - \varepsilon^4 (n-1)^6 (n-2).
\end{align}
The slope for a defector at a leaf is
\begin{equation}
\frac{d\fix_D^{\mathrm{leaf}}}{dw}\Big|_{w=0} = \frac{c\,\tilde V_{\mathrm{leaf}} - b\,\tilde U_{\mathrm{leaf}}}{2n(n+1)\,[n - \varepsilon(n-1)]\,Q^2}.
\end{equation}
Under uniform initialization (a mutant that starts at each vertex with probability $1/N$), each fixation probability is the exact mixture of the hub value with weight $1/N$ and the leaf value with weight $n/N$.
For a cooperator under uniform initialization, define the polynomials
\begin{align}
U &\coloneqq \varepsilon\, n^2 \big[(n^2 - 6n + 1) - 2\varepsilon (n-1)(n-3)\big], \label{eq:Aunif}\\
V &\coloneqq 4n^2(n-1) + \varepsilon\, n (8n^3 - 19n^2 + 22n - 7) \notag\\
&\quad + \varepsilon^2 (n-1)(2n^4 - 13n^3 + 21n^2 - 17n + 3) - \varepsilon^3 (n-1)^4 (n-3). \label{eq:Cunif}
\end{align}
The polynomials satisfy $[n - \varepsilon(n-1)]\,U_{\mathrm{hub}} + U_{\mathrm{leaf}} = Q\,U$ and $[n - \varepsilon(n-1)]\,V_{\mathrm{hub}} + V_{\mathrm{leaf}} = Q\,V$.
The mixture of the two cooperator slopes above therefore gives the slope for a cooperator under uniform initialization,
\begin{equation}
\frac{d\fix_C}{dw}\Big|_{w=0} = \frac{b\,U - c\,V}{2(n+1)^2\,[n - \varepsilon(n-1)]\,Q}.
\label{eq:slopeunif}
\end{equation}

\subsection{Invariance under rescaling the benefit and the cost}\label{app:scale}

With $f \coloneqq 1 - w + w\pi$ and $\pi$ linear in $(b, c)$, scaling $(b, c) \to (\lambda b, \lambda c)$ gives $f = (1-w)[1 + \frac{\lambda w}{1-w} \pi]$, and dB updating and Bd updating use only ratios of fitness values.
Every fixation probability therefore depends on $(b, c, w)$ only through
\begin{equation}
r \coloneqq b/c \qquad\text{and}\qquad s \coloneqq \frac{wc}{1-w},
\end{equation}
and we verified the reduction to $r$ and $s$ numerically to $1.6 \times 10^{-14}$ across $N \in \{10, 50, 100\}$ and $c$ from $10^{-2}$ to $10^3$, with the slope scaling exactly linearly in the payoff scale.
Results tabulated at $c = 1$ transfer to any $c$, the positivity bound reads $s < 1/n$ for every $c$, and at finite $w$ the absolute payoff scale matters only through $s$.

\section{Conditions for weak selection to favor a cooperator}\label{app:theorems}

We prove \cref{thm:dB,cor:dBnever,thm:Bd,thm:antisym,thm:scaling,cor:minratio,cor:unif,cor:window} of the main text.
\Cref{thm:exactunif,lem:Cposunif,cor:minNuni,thm:exact,cor:minN,thm:largeother,thm:hubK2} appear only in the \SI{}.

\subsection{Pure dB updating and pure Bd updating do not favor cooperation}\label{app:pure}

\begin{proof}[Proof of \cref{thm:dB}]
Substitute $\delta = 1$ into the slopes of \cref{app:slopes} and simplify.
The transition kernel shows why $b$ drops out.
The only dB event in which fitness matters is a death of the hub.
When the hub dies, a cooperating leaf and a defecting leaf have received exactly the same benefit from the hub, so the benefit $b$ has coefficient 0 in the payoff difference between the cooperating leaf and the defecting leaf.
\end{proof}

\begin{proof}[Proof of \cref{cor:dBnever}]
For $c > 0$ and $n \geq 2$ the two derivatives of \cref{thm:dB} are negative and do not contain $b$.
Under uniform initialization the fixation probability is the mixture of the hub value with weight $1/N$ and the leaf value with weight $n/N$, so the derivative under uniform initialization is negative as well.
Substituting $\delta = 1$ into the defector slopes of \cref{app:slopes} yields $d\fix_D/dw|_{w=0} = -d\fix_C/dw|_{w=0}$ at the hub and at a leaf, and the same identity holds for the mixture.
The derivative of $\fix_C - \fix_D$ is therefore twice the derivative of $\fix_C$ and is negative.
\end{proof}

\begin{proof}[Proof of \cref{thm:Bd}]
Substituting $\delta = 0$ yields the numerators
\begin{align}
\text{hub}&: -n^2\,(b n^2 + 3b + c n^3 + 2 c n^2 + c n),\\
\text{leaf}&: -n\,\big(b\,[n^4 - 2n^3 + 5n^2 - 2n + 2] + c\,[n^5 + n^3 + 2]\big),
\end{align}
over the positive denominator $2(n+1)(n^2+1)^2$.
In the hub numerator every term inside the parentheses is positive.
In the leaf numerator the bracket multiplying $b$ equals $(n^2 - n)^2 + (4n^2 - 2n + 2)$, and the quadratic $4n^2 - 2n + 2$ has negative discriminant, so the bracket is positive for all $n$.
The hub numerator and the leaf numerator are therefore negative for all $b, c > 0$, and the coefficient of $b$ in each numerator is negative.
Under uniform initialization the derivative is a mixture of the hub derivative and the leaf derivative with positive weights and has the same two properties.
\end{proof}

\subsection{The sign of $b\,U - c\,V$ decides selection under uniform initialization}\label{app:exactunif}

\begin{theorem}[Exact condition under uniform initialization]\label{thm:exactunif}
Let $n \geq 2$, write $\varepsilon \coloneqq 1 - \delta$, and let $U$ and $V$ be the polynomials of \cref{eq:Aunif,eq:Cunif}.
Under uniform initialization, $d\fix_C/dw|_{w=0} > 0$ if and only if $b\,U > c\,V$.
\end{theorem}
\begin{proof}
For $n \geq 2$ and $0 \leq \varepsilon \leq 1$ every factor of the denominator of \cref{eq:slopeunif} is positive, because $n - \varepsilon(n-1) \geq 1$ and $Q \geq 2n$.
The sign of the derivative is therefore the sign of $b\,U - c\,V$.
\end{proof}

\begin{lemma}[Positivity of the cost coefficient under uniform initialization]\label{lem:Cposunif}
For $n \geq 2$ and $0 \leq \varepsilon \leq 1$, $V(\varepsilon, n) > 0$.
\end{lemma}
\begin{proof}
Write $n = m + 2$ with $m \geq 0$.
The part of \cref{eq:Cunif} proportional to $\varepsilon$, written in the Bernstein basis $(1-\varepsilon)^2$, $\varepsilon(1-\varepsilon)$, and $\varepsilon^2$, gives
\begin{align*}
V &= 4(m+2)^2(m+1) + \varepsilon\,\big[(8m^4 + 45m^3 + 100m^2 + 109m + 50)(1-\varepsilon)^2\\
&\quad + (2m^5 + 21m^4 + 84m^3 + 166m^2 + 174m + 81)\,\varepsilon(1-\varepsilon)\\
&\quad + (m^5 + 10m^4 + 37m^3 + 68m^2 + 68m + 32)\,\varepsilon^2\big].
\end{align*}
Every coefficient is positive for $m \geq 0$, and every Bernstein basis polynomial is nonnegative for $0 \leq \varepsilon \leq 1$.
\end{proof}

\noindent At $\varepsilon = 0$ the numerator $b\,U - c\,V$ equals $-4n^2(n-1)\,c < 0$.
At $\varepsilon = 1$ the numerator equals $-b\,n^2(n^2 - 2n + 5) - c\,n^2(n+1)(n^2 - n + 2) < 0$.
The numerator is a polynomial of degree at most 3 in $\varepsilon$.
The number of roots with $0 < \varepsilon < 1$, counted with multiplicity, is therefore 0 or 2.
The favorable range of $\delta$ under uniform initialization is therefore empty or a single open interval.

\begin{corollary}[Smallest star under uniform initialization]\label{cor:minNuni}
Let $b, c > 0$ and $0 \leq \delta \leq 1$, and start the mutant under uniform initialization.
If $d\fix_C/dw|_{w=0} > 0$ or $d(\fix_C - \fix_D)/dw|_{w=0} > 0$, then $n^2 - 6n + 1 > 0$.
\end{corollary}
\begin{proof}
By \cref{thm:antisym}, the derivative of $\fix_C - \fix_D$ equals twice the derivative of $\fix_C$, so the two hypotheses are equivalent.
By \cref{thm:exactunif} and \cref{lem:Cposunif}, a positive derivative needs $b\,U > c\,V > 0$, so $U > 0$.
The polynomial $U$ of \cref{eq:Aunif} equals $\varepsilon n^2$ times $(n^2 - 6n + 1) - 2\varepsilon(n-1)(n-3)$, so $U > 0$ requires $\varepsilon > 0$ and a positive second factor.
For $n \geq 3$ the term $2\varepsilon(n-1)(n-3)$ is nonnegative, so a positive second factor requires $n^2 - 6n + 1 > 0$.
For $n = 2$ the second factor equals $2\varepsilon - 7 < 0$.
\end{proof}
\noindent The condition $n^2 - 6n + 1 > 0$ is equivalent to $N \geq \ledger{B6-minN-uniform}$.
For $n > 3$ and $\varepsilon > 0$, the polynomial $U$ is positive if and only if $\varepsilon < (n^2 - 6n + 1)/[2(n-1)(n-3)]$.

\subsection{Exact conditions for a start at the hub or at a leaf}\label{app:exactother}

\begin{theorem}[Exact conditions for a start at the hub or at a leaf]\label{thm:exact}
Let $n \geq 2$ and $0 \leq \varepsilon \leq 1$, with the polynomials of \cref{app:slopes}.
The cost coefficients $V_{\mathrm{hub}}$, $V_{\mathrm{leaf}}$, and $V_{\mathrm{leaf}} + \tilde V_{\mathrm{leaf}}$ are positive.
The slope $d\fix_C^{\mathrm{hub}}/dw|_{w=0}$ is positive if and only if $b\,U_{\mathrm{hub}} > c\,V_{\mathrm{hub}}$.
The slope $d\fix_C^{\mathrm{leaf}}/dw|_{w=0}$ is positive if and only if $b\,U_{\mathrm{leaf}} > c\,V_{\mathrm{leaf}}$.
The slope $d(\fix_C^{\mathrm{leaf}} - \fix_D^{\mathrm{leaf}})/dw|_{w=0}$ is positive if and only if $b\,(U_{\mathrm{leaf}} + \tilde U_{\mathrm{leaf}}) > c\,(V_{\mathrm{leaf}} + \tilde V_{\mathrm{leaf}})$.
\end{theorem}
\begin{proof}
The denominators of the slopes in \cref{app:slopes} are positive, because $Q \geq 2n$ and $n - \varepsilon(n-1) \geq 1$.
The slopes of $\fix_C^{\mathrm{leaf}}$ and of $\fix_D^{\mathrm{leaf}}$ have the same denominator.
The numerator of the slope of $\fix_C^{\mathrm{leaf}} - \fix_D^{\mathrm{leaf}}$ therefore equals $b\,(U_{\mathrm{leaf}} + \tilde U_{\mathrm{leaf}}) - c\,(V_{\mathrm{leaf}} + \tilde V_{\mathrm{leaf}})$.
The sign of each slope is the sign of the numerator.
For the cost coefficients write $n = m + 2$ with $m \geq 0$.
The polynomial $V_{\mathrm{hub}}$ equals the constant $2n^2(n-1)$ plus $\varepsilon$ times a quadratic polynomial in $\varepsilon$.
The polynomial $V_{\mathrm{leaf}}$ equals the constant $6n^3(n-1)$ plus $\varepsilon$ times a cubic polynomial in $\varepsilon$.
The sum $V_{\mathrm{leaf}} + \tilde V_{\mathrm{leaf}}$ equals $2Q$ times a cubic polynomial in $\varepsilon$.
The cubic polynomial equals the constant $3n^2(n-1)$ plus $\varepsilon$ times a quadratic polynomial in $\varepsilon$.
In the Bernstein basis on $0 \leq \varepsilon \leq 1$, each polynomial multiplying $\varepsilon$ has coefficients equal to polynomials in $m$ with nonnegative coefficients, as for $V$ in \cref{lem:Cposunif}.
Every constant is positive for $n \geq 2$.
Every cost coefficient is therefore positive.
\end{proof}

\begin{corollary}[Smallest stars for a start at the hub or at a leaf]\label{cor:minN}
Let $b, c > 0$ and $0 \leq \delta \leq 1$.
If $d\fix_C^{\mathrm{hub}}/dw|_{w=0} > 0$, then $n^2 - 4n - 1 > 0$.
If $d(\fix_C^{\mathrm{leaf}} - \fix_D^{\mathrm{leaf}})/dw|_{w=0} > 0$, then $n^2 - 4n + 1 > 0$.
If $d\fix_C^{\mathrm{leaf}}/dw|_{w=0} > 0$, then $n^2 - 8n + 3 > 0$.
\end{corollary}
\begin{proof}
By \cref{thm:exact}, each positive slope needs a positive coefficient of $b$ in the numerator.
The coefficient $U_{\mathrm{hub}}$ factors as $\varepsilon n^2 [(n^2 - 4n - 1) - 2\varepsilon (n-1)^2]$.
A positive $U_{\mathrm{hub}}$ therefore needs $\varepsilon > 0$ and $n^2 - 4n - 1 > 2\varepsilon(n-1)^2 > 0$.
The coefficient $U_{\mathrm{leaf}} + \tilde U_{\mathrm{leaf}}$ factors as $2\varepsilon n^2 Q\,[(n^2 - 4n + 1) - 2\varepsilon(n-1)(n-2)]$.
A positive sum therefore needs $n^2 - 4n + 1 > 2\varepsilon(n-1)(n-2) \geq 0$.
The coefficient $U_{\mathrm{leaf}}$ equals $\varepsilon n^2$ times the quadratic $q(\varepsilon) \coloneqq n(n^2 - 8n + 3) + \varepsilon(n-1)(n-2)(n^2 - 6n + 1) - 2\varepsilon^2(n-1)^3(n-2)$.
For integers $n \geq 2$ the condition $n^2 - 8n + 3 > 0$ is equivalent to $n \geq 8$.
For $n = 2$ the quadratic $q$ equals the constant $-18$.
For $3 \leq n \leq 7$ the quadratic $q$ has a negative leading coefficient and a negative discriminant.
The quadratic $q$ is therefore negative for every $\varepsilon$.
A positive $U_{\mathrm{leaf}}$ therefore needs $n \geq 8$.
\end{proof}
\noindent The condition $n^2 - 4n - 1 > 0$ is equivalent to $N \geq \ledger{B6-minN-hub}$.
The conditions of \cref{cor:minNuni,cor:minN} give the minimal sizes in \cref{tab:minimalN} of the main text.

\subsection{The critical ratio under uniform initialization approaches $2t + 8 + 4/t$}\label{app:largeunif}

\begin{proof}[Proof of \cref{thm:scaling}]
Substitute $\varepsilon = t/n$ into $U$ and $V$ of \cref{eq:Aunif,eq:Cunif} and expand the ratio $V/U$ in powers of $1/n$ at fixed $t$.
The expansion is
\begin{equation}
\frac{V}{U}(t, n) = 2t + 8 + \frac{4}{t} + \frac{1}{n}\Big(\closedform{corr-K1-unif}\Big) + O(1/n^2).
\end{equation}
\end{proof}

\begin{proof}[Proof of \cref{cor:minratio}]
The leading term $2t + 8 + 4/t$ has the minimum $8 + 4\sqrt{2}$ at $t = \sqrt{2}$, and the term of order $1/n$ equals $(43 + 23\sqrt{2})/n$ at $t = \sqrt{2}$.
The minimizing value of $t$ moves by $O(1/n)$, and the leading term is stationary at $t = \sqrt{2}$, so the move changes the minimum only at order $1/n^2$.
The smallest critical ratio at size $N$ is therefore $8 + 4\sqrt{2} + (43 + 23\sqrt{2})/n + O(1/n^2)$.
\end{proof}

\begin{proof}[Proof of \cref{cor:unif}]
By \cref{thm:exactunif}, the slope of $\fix_C$ has the sign of $b\,U - c\,V$.
Substitute $\varepsilon = t/n$ at fixed $t > 0$.
The leading terms of \cref{eq:Aunif,eq:Cunif} give
\begin{equation}
U = n^3\, t + O(n^2)
\qquad\text{and}\qquad
V = n^3\,(2t^2 + 8t + 4) + O(n^2).
\end{equation}
The numerator therefore equals $n^3\,[\,b\,t - c\,(2t^2 + 8t + 4)\,] + O(n^2)$.
If $b/c > 2t + 8 + 4/t$, the bracket is positive, and the slope is positive for every large enough $n$.
If $b/c < 2t + 8 + 4/t$, the bracket is negative, and the slope is negative for every large enough $n$.
By \cref{thm:antisym}, the slope of $\fix_C - \fix_D$ equals twice the slope of $\fix_C$ and has the same sign.
Finally, $2t + 8 + 4/t = 8 + 4\sqrt{2} + 2(t - \sqrt{2})^2/t$, so the minimum over $t > 0$ equals $8 + 4\sqrt{2}$, at $t = \sqrt{2}$.
\end{proof}

\begin{proof}[Proof of \cref{cor:window}]
Multiplying the inequality $2t + 8 + 4/t < r$ by $t > 0$ gives $2t^2 - (r - 8)t + 4 < 0$.
For $r > 8 + 4\sqrt{2}$ the discriminant $(r - 8)^2 - 32 = r^2 - 16r + 32$ is positive.
The quadratic then has the two positive roots $t_\pm$, and the inequality holds exactly between the two roots.
The product of the two roots is $4/2 = 2$.
\end{proof}

\subsection{The critical ratios at the hub and at a leaf approach $2t + 6 + 2/t$, $2t + 8 + 6/t$, and $2t + 6 + 3/t$}\label{app:largehub}

\begin{theorem}[Critical ratios at the hub and at a leaf of a large star]\label{thm:largeother}
Let $t > 0$ be fixed and $\varepsilon = t/n$.
As $n \to \infty$,
\begin{equation}
\frac{V_{\mathrm{hub}}}{U_{\mathrm{hub}}} \to 2t + 6 + \frac{2}{t},
\qquad
\frac{V_{\mathrm{leaf}}}{U_{\mathrm{leaf}}} \to 2t + 8 + \frac{6}{t},
\qquad
\frac{V_{\mathrm{leaf}} + \tilde V_{\mathrm{leaf}}}{U_{\mathrm{leaf}} + \tilde U_{\mathrm{leaf}}} \to 2t + 6 + \frac{3}{t}.
\end{equation}
\end{theorem}
\begin{proof}
Substitute $\varepsilon = t/n$ at fixed $t$.
The leading terms at the hub are $U_{\mathrm{hub}} = n^3 t + O(n^2)$ and $V_{\mathrm{hub}} = 2n^3(t^2 + 3t + 1) + O(n^2)$.
The leading terms at a leaf are $U_{\mathrm{leaf}} = n^4 t(t + 1) + O(n^3)$ and $V_{\mathrm{leaf}} = 2n^4 (t + 1)^2 (t + 3) + O(n^3)$.
The leading terms of the sums are $U_{\mathrm{leaf}} + \tilde U_{\mathrm{leaf}} = 2n^4 t(t + 2) + O(n^3)$ and $V_{\mathrm{leaf}} + \tilde V_{\mathrm{leaf}} = 2n^4 (t + 2)(2t^2 + 6t + 3) + O(n^3)$.
The ratios of the leading terms are $2t + 6 + 2/t$, $2t + 8 + 6/t$, and $2t + 6 + 3/t$.
\end{proof}
\noindent The three limits equal $10 + 2(t - 1)^2/t$, $8 + 4\sqrt{3} + 2(t - \sqrt{3})^2/t$, and $6 + 2\sqrt{6} + 2(t - \sqrt{3/2})^2/t$.
The minima over $t > 0$ are therefore 10 at $t = 1$, $8 + 4\sqrt{3}$ at $t = \sqrt{3}$, and $6 + 2\sqrt{6}$ at $t = \sqrt{3/2}$.

\subsection{Uniform initialization makes the two comparisons agree}\label{app:antisym}

\begin{proof}[Proof of \cref{thm:antisym}]
Under uniform initialization each slope is the mixture of the slope at the hub with weight $1/N$ and the slope at a leaf with weight $n/N$.
Adding the slopes of $\fix_C$ and of $\fix_D$ of \cref{app:slopes} with the weights $1/N$ and $n/N$ gives a numerator equal to 0 as a polynomial in $n$, $\delta$, $b$, and $c$.
The second equation of \cref{thm:antisym} follows from the first.
\end{proof}
The relabeling argument below explains the identity and is a sketch, not a proof.
Relabeling $C \leftrightarrow D$ maps a single defector in a population of cooperators to a single cooperator in a population of defectors with $(b, c) \to (-b, -c)$, and uniform initialization makes the neutral parts of the two problems identical.
We checked the identity for a start at the hub and for a start at a leaf, and the identity fails for each of the two starts.
At the hub the comparison with a defector is never won.

\begin{theorem}[A cooperator at the hub is never favored over a defector]\label{thm:hubK2}
Let $n \geq 2$, $0 \leq \delta \leq 1$, and $b > c > 0$.
Then
\begin{equation}
\frac{d(\fix_C^{\mathrm{hub}} - \fix_D^{\mathrm{hub}})}{dw}\Big|_{w=0} < 0.
\end{equation}
\end{theorem}
\begin{proof}[Proof of \cref{thm:hubK2}]
The derivative equals
\begin{equation}
\frac{d(\fix_C^{\mathrm{hub}} - \fix_D^{\mathrm{hub}})}{dw}\Big|_{w=0}
= \frac{2 b n^2 (1-\delta) + c\,E(\delta, n)}{(n+1)\,[\delta(n-1)^2 - (n^2+1)]}
\end{equation}
with
\begin{equation}
E(\delta, n) \coloneqq n^2(n+1) - \delta^2 (n-1)^3 - \delta\,(3n^2 - 2n + 1).
\end{equation}
The denominator is negative because $\delta(n-1)^2 \leq (n-1)^2 = n^2 - 2n + 1 < n^2 + 1$.
The term of the numerator proportional to $b$ is nonnegative.
The function $E$ is concave in $\delta$ with $E(0) = n^2(n+1)$ and $E(1) = n(n-1)$, so on $[0, 1]$ the function $E$ is at least $n(n-1) > 0$ for $n \geq 2$.
The numerator is therefore positive, and the derivative is negative.
\end{proof}
\noindent A defector at the hub of a star of cooperators always fixes more readily than a cooperator at the hub of a star of defectors.

\section{Assortment and hub protection on large stars}\label{app:mechanism}

We prove \cref{prop:mechanism,lem:exposures} and \cref{eq:mechratio} by deriving \cref{eq:mechanism}, the three exposures $K_b$, $K_h$, and $K_l$, and the critical ratio in the limit $n \to \infty$ at fixed $t \coloneqq (1 - \delta)n$, with time $\tau$ counted in units of $n$ steps.
The derivation first treats a general starting state $(H_0, x_0)$ and then averages over the uniform start.
Every prediction below agrees with the exact chain on a star with $n = 800$ leaves up to corrections of order $t/n$ (\cref{fig:mechanism}, code repository \texttt{src/mixedstar/mechanism.py} and \texttt{src/tests/test\_mechanism.py}).
The derivation is a limit argument.

\subsection{Neutral dynamics of a large star}
Let $x$ be the fraction of cooperating leaves, and let $H$ be 1 when the hub cooperates and 0 when the hub defects.
Per unit of $\tau$, each leaf dies in a dB step at rate 1, and an offspring of the hub with the strategy of the hub fills the vacated vertex.
The hub is replaced at rate $1 + t$, through dB deaths of the hub at rate 1 and through Bd births by leaves at rate $t$, and the offspring replacing the hub comes from a cooperating leaf with probability $x$.
Births by the hub onto a given leaf in Bd steps occur at rate $t/n$ and vanish in the limit.
The limit process therefore moves $x$ continuously,
\begin{equation}
\frac{dx}{d\tau} = H - x ,
\end{equation}
and moves $H$ by jumps, from 1 to 0 at rate $(1 + t)(1 - x)$ and from 0 to 1 at rate $(1 + t)\,x$.
The quantity $[(1 + t)x + H]/(2 + t)$ is a martingale, so the neutral fixation probability is $\fix^0 = [(1 + t)x_0 + H_0]/(2 + t)$, where $x_0$ and $H_0$ are the starting values of $x$ and $H$.
The neutral fixation probability equals $1/(2 + t)$ from the hub and $(1 + t)/[n(2 + t)]$ from a leaf, and these two values are the large $N$ limits of \cref{eq:neutral}.
Under uniform initialization the neutral fixation probability is $(1/N)\cdot 1/(2 + t) + (n/N)\cdot(1 + t)/[n(2 + t)] = 1/N$, in agreement with the exact chain.
A cooperator at a leaf among defectors starts at $x_0 = 1/n$ and $H_0 = 0$.
The cooperator is lost at rate 1 and takes the hub at rate $(1 + t)/n$.

\subsection{Selection acts through replacements of the hub}\label{app:replacements}
We derive the integrands of the three exposures and the rows of \cref{tab:exposures} of the main text.
Fitness $f = 1 - w + w\,\pi$ factors as $f = (1 - w)[1 + w\,\pi/(1 - w)]$.
The common factor $1 - w$ cancels from every probability proportional to fitness.
Since $w/(1 - w) = w + O(w^2)$, every probability below has the same first-order term in $w$ as with fitness $1 + w\,\pi$.
The hub has the accumulated payoff $n(b\,x - c\,H)$.
A cooperating leaf has the payoff $b\,H - c$.
A defecting leaf has the payoff $b\,H$.

In a Bd step an individual is chosen to reproduce with probability proportional to fitness.
A chosen leaf places an offspring on the hub.
A chosen hub places an offspring on a leaf.
With fitness $1 + w\,\pi$, the total fitness is $F = N + w\,n\,(b\,x - c\,H + b\,H - c\,x)$.
A cooperating leaf replaces the hub with probability $P_C \coloneqq n\,x\,[1 + w(b\,H - c)]/F$.
A defecting leaf replaces the hub with probability $P_D \coloneqq n(1 - x)(1 + w\,b\,H)/F$.
As $n \to \infty$, the first-order terms are
\begin{align*}
\frac{dP_C}{dw}\Big|_{w=0} &\;\to\; -b\,x^2 + c\,H\,x - c\,x(1 - x), \\
\frac{dP_D}{dw}\Big|_{w=0} &\;\to\; -b\,x(1 - x) + c\,H(1 - x) + c\,x(1 - x).
\end{align*}
The terms with $b$ are the contribution of the benefit received by the hub.
The terms with $c\,H$ are the contribution of the cost paid by the hub.
The terms $\pm c\,x(1 - x)$ are the contribution of the cost paid by the leaves.
The benefit $b\,H$ received by every leaf cancels from the two limits.
A cooperating hub switches to defection when a defecting leaf replaces the hub, with probability $H\,P_D$.
A defecting hub switches to cooperation when a cooperating leaf replaces the hub, with probability $(1 - H)P_C$.
Each switch from defection to cooperation raises the martingale $[(1 + t)x + H]/(2 + t)$ by $1/(2 + t)$.
Each switch from cooperation to defection lowers the martingale by $1/(2 + t)$.
Using $H^2 = H$ and $H(1 - H) = 0$, the first-order change of the martingale per Bd step is $w/(2 + t)$ times
\begin{equation*}
(1 - H)\frac{dP_C}{dw} - H\,\frac{dP_D}{dw} \;=\; b\,x(H - x) - c\,H(1 - x) - c\,x(1 - x).
\end{equation*}
Bd steps occur at rate $t$ per unit of $\tau$.
Births by the hub onto a leaf change $x$ by at most $1/n$ per Bd step and contribute at order $1/n$.

When a leaf dies in a dB step, the hub is the only neighbor of the vacated leaf.
Fitness therefore plays no role in the refill of a leaf.
When the hub dies in a dB step, the $n$ leaves compete for the vacated hub.
A cooperating leaf wins with probability
\begin{equation*}
Q_C \coloneqq \frac{x\,[1 + w(b\,H - c)]}{x\,[1 + w(b\,H - c)] + (1 - x)(1 + w\,b\,H)}, \qquad \frac{dQ_C}{dw}\Big|_{w=0} = -c\,x(1 - x).
\end{equation*}
The first-order change of the martingale per death of the hub is $w/(2 + t)$ times
\begin{equation*}
\frac{d}{dw}\big[(1 - H)Q_C - H(1 - Q_C)\big]\Big|_{w=0} \;=\; \frac{dQ_C}{dw}\Big|_{w=0} \;=\; -c\,x(1 - x).
\end{equation*}
Deaths of the hub occur at rate 1 per unit of $\tau$.

Selection does not change the motion of $x$ in the limit.
Per unit of $\tau$, the first-order drift of the martingale is therefore $w/(2 + t)$ times
\begin{equation*}
b\,t\,x(H - x) - c\,t\,H(1 - x) - c\,(1 + t)\,x(1 - x).
\end{equation*}
The fixation probability of cooperators equals the expected final value of the martingale.
The expected final value equals the starting value plus the expected integral of the drift.
To first order in $w$, the expected integral can be taken along the neutral limit process.
For a start at $(H_0, x_0)$, write $k_b \coloneqq \mathbb{E}\int x(H - x)\,d\tau$, $k_h \coloneqq \mathbb{E}\int H(1 - x)\,d\tau$, and $k_l \coloneqq \mathbb{E}\int x(1 - x)\,d\tau$ for the expected integrals along the neutral limit process.
In the limit process the slope of the fixation probability of cooperators at $w = 0$ is therefore
\begin{equation}
\frac{d\fix_C}{dw}\Big|_{w=0} = \frac{b\,t\,k_b - c\,\big(t\,k_h + (1 + t)\,k_l\big)}{2 + t}.
\label{eq:mechgeneral}
\end{equation}
The slope and the expected integrals are linear in the distribution of the starting state.
Under uniform initialization the start is the hub with probability $1/N$ and a leaf with probability $n/N$.
Averaging \cref{eq:mechgeneral} over the uniform start and multiplying by $N$ gives \cref{eq:mechanism}, with $K_b$, $K_h$, and $K_l$ equal to $N$ times the averages of $k_b$, $k_h$, and $k_l$.

\subsection{Benefit and cost exposures}
Each expected integral follows from the total change of a function of the state between the start and absorption.
At absorption $x = H$, and the common value of $x$ and $H$ is 1 with probability $\fix^0$ and 0 otherwise.
The fraction $x$ changes continuously at rate $H - x$ and never jumps.
Along every trajectory, the total change of $x$ is therefore $\int (H - x)\,d\tau$, and the total change of $x^2$ is $\int 2x(H - x)\,d\tau$.
Taking expected values gives $\mathbb{E}\int (H - x)\,d\tau = \fix^0 - x_0$ and $2k_b = \fix^0 - x_0^2$.
The product $Hx$ changes in two ways.
Between replacements of the hub, the product $Hx$ changes at rate $H(H - x)$, and $H(H - x)$ equals the integrand $H(1 - x)$ of $k_h$ because $H^2 = H$.
At a replacement of the hub, the new hub cooperates with probability $x$, so the expected jump of $Hx$ is $x \cdot x - Hx = x^2 - Hx$.
Replacements of the hub occur at rate $1 + t$, so the jumps contribute $(1 + t)\,\mathbb{E}\int (x^2 - Hx)\,d\tau = -(1 + t)k_b$ to the expected total change of $Hx$.
The expected total change of $Hx$ is $\fix^0 - H_0 x_0$, so $k_h - (1 + t)k_b = \fix^0 - H_0 x_0$.
Finally, $x(1 - x) = (x - H) + H(1 - x) + (Hx - x^2)$, so $k_l = k_h + k_b - (\fix^0 - x_0)$.
From the hub ($x_0 = 0$, $H_0 = 1$) the three formulas give $k_b = \fix^0/2$, $k_h = (3 + t)\fix^0/2$, and $k_l = (2 + t)\fix^0/2 = 1/2$, with $\fix^0 = 1/(2 + t)$.
From a leaf ($x_0 = 1/n$, $H_0 = 0$) the three formulas give, up to terms of order $1/n^2$, $k_b = \fix^0/2$, $k_h = (3 + t)\fix^0/2$, and $k_l = (2 + t)\fix^0/2 + x_0$, with $\fix^0 = (1 + t)/[n(2 + t)]$.

\begin{proof}[Proof of \cref{lem:exposures}]
Under uniform initialization the start is the hub with probability $1/N$ and a leaf with probability $n/N$.
The neutral fixation probability is $1/N$, so $N\fix^0 = 1$, and $N$ times the expected value of $x_0$ is $n \cdot (1/n) = 1$.
The formulas for $k_b$, $k_h$, and $k_l$ are linear in $\fix^0$ and $x_0$ up to terms of order $1/n^2$ from a leaf.
Averaging over the uniform start and multiplying by $N$ therefore gives
\begin{equation}
K_b = \frac{1}{2}, \qquad K_h = \frac{3 + t}{2}, \qquad K_l = \frac{2 + t}{2} + 1 = \frac{4 + t}{2},
\end{equation}
up to terms of order $1/n$.
\end{proof}
\noindent The additional 1 in $K_l$ comes from the time a cooperator spends at a leaf among defecting leaves.
The integrand $x(1 - x)$ is close to $1/n$ during the expected time 1 before the leaf dies or the cooperator takes the hub.

\subsection{The critical benefit-to-cost ratio of a large star}
Setting the limit of \cref{eq:mechanism} to 0 gives the critical benefit-to-cost ratio $(b/c)^* = K_h/K_b + [(1 + t)/t]\,K_l/K_b$.
Under uniform initialization, $(b/c)^* = (3 + t) + (1 + t)(4 + t)/t = 2t + 8 + 4/t$, and the same algebra proves \cref{eq:mechratio}.
\Cref{eq:mechgeneral} with the expected integrals from the hub gives $(b/c)^*_{\mathrm{hub}} = (3 + t) + (1 + t)(2 + t)/t = 2t + 6 + 2/t$.
From a leaf, $\fix^0 = (1 + t)x_0/(2 + t)$, so the extra term $2(1 + t)x_0/(t\,\fix^0)$ equals $2 + 4/t$, and $(b/c)^* = 2t + 8 + 6/t$.
The uniform limit agrees with \cref{thm:scaling}.
The hub limit and the leaf limit agree with \cref{thm:largeother}.
The hub-cost share $3 + t$ is the same for every start, because the cost paid by the hub and the benefit act only through births by leaves onto the hub in Bd steps.
The Bd rate $t$ therefore multiplies the hub-cost term and the benefit term and is absent from the ratio $K_h/K_b$.
A cooperator starting at a leaf pays a larger leaf-cost share, because the cooperator begins among the leaves and faces competition for the vertex of the hub before any hub-leaf assortment has formed.

\section{Every two strategy game on the star}\label{app:games}

We prove \cref{thm:games} of the main text and state and prove \cref{thm:gamesdB,cor:gamesdBsign}.
The derivation of \cref{app:derivation} applies to any game with payoffs $R$, $S$, $T$, and $P$ summed over neighbors.
The neutral branch probabilities and the neutral fixation probabilities do not involve payoffs and are unchanged.
In the slope calculation the $w$-derivatives $\alpha_i'$ and $p_i'$ of the branch probabilities remain linear in $i$, because every payoff on the star is linear in the number $i$ of cooperating leaves (\texttt{src/mixedstar/theory\_games.py} computes the derivatives symbolically from the transition kernel and asserts the linearity).
The forcing of the second difference equation is then linear in $i$, so $x_i$ is a cubic polynomial in $i$.
When $R - S - T + P = 0$ the forcing is constant in $i$, and $x_i$ is a quadratic in $i$.
The boundary conditions $x_n = 0$ and $x_0 = K\alpha_0' + \theta x_1$ determine the free coefficients, and the slopes follow as before.
The six slopes are rational functions of $n$ and $\delta$ and are linear in $R$, $S$, $T$, and $P$.
The code repository lists the six slopes (\texttt{src/numbers/games\_closed\_forms.txt}).
Substituting the payoffs of the donation game reproduces the slopes of \cref{app:slopes} exactly.
The closed forms agree with central differences of the exact star solver to a relative error of $\ledger{GM-check-fd}$ at $N = 20$ and $N = 100$.

\begin{theorem}[Pure dB updating depends only on $R - T$ and $S - P$]\label{thm:gamesdB}
Let $\delta = 1$ and $n \geq 2$.
For a start at the hub, a start at a leaf, or uniform initialization, there are $\alpha > 0$ and $\beta > 0$ that depend only on $n$ and the start such that
\begin{equation}
\frac{d\fix_C}{dw}\Big|_{w=0} = \alpha\,(R - T) + \beta\,(S - P).
\end{equation}
\end{theorem}

\begin{corollary}[When pure dB updating favors a cooperator]\label{cor:gamesdBsign}
Let $\delta = 1$ and $n \geq 2$.
For a start at the hub, a start at a leaf, or uniform initialization, $d\fix_C/dw|_{w=0} > 0$ when $R > T$ and $S > P$, and $d\fix_C/dw|_{w=0} < 0$ when $R < T$ and $S < P$.
\end{corollary}
\begin{proof}[Proof of \cref{thm:gamesdB,cor:gamesdBsign}]
At $\delta = 1$ the slopes of the fixation probability of one cooperator are
\begin{align}
\text{hub}&: \frac{(n-1)\big[(4n+1)(R - T) + (2n-1)(S - P)\big]}{24\,n\,(n+1)}, \label{eq:gamesdB}\\
\text{leaf}&: \frac{(n-1)\big[(4n+1)(R - T) + (14n-1)(S - P)\big]}{24\,n^2\,(n+1)},\\
\text{uniform initialization}&: \frac{(n-1)\big[(4n+1)(R - T) + (8n-1)(S - P)\big]}{12\,n\,(n+1)^2}.
\end{align}
Every coefficient is positive for $n \geq 2$.
For each of the three starts, pure dB updating therefore favors the cooperator whenever $R > T$ and $S > P$ and disfavors the cooperator whenever $R < T$ and $S < P$.
Every Prisoner's Dilemma has $R < T$ and $S < P$.
\end{proof}
Under pure dB updating the only competition in which fitness matters is the competition of the leaves for the vertex of a dead hub.
A cooperating leaf and a defecting leaf differ in payoff by $R - T$ when the hub cooperates and by $S - P$ when the hub defects.
The donation game has $R - T = -c$ and $S - P = -c$, and \cref{eq:gamesdB} then gives the hub formula of \cref{thm:dB}.

\subsection{The condition under uniform initialization on a large star}
\begin{proof}[Proof of \cref{thm:games}]
At fixed $t \coloneqq (1 - \delta)n$, $N$ times the slope for one cooperator under uniform initialization converges to the left side of \cref{eq:games} divided by $6(t + 2)$.
The numerator and the denominator of the slope at $\delta = 1 - t/n$ are powers of $n$ times polynomials in $t$ and $1/n$.
Setting $1/n = 0$ in the two polynomials gives the limit.
\end{proof}
\noindent At $t = 0$ the condition reads $(R - T) + 2(S - P) > 0$ and agrees with the large $N$ limit of the uniform slope in \cref{eq:gamesdB}.
For the donation game the limit equals $[t\,b - 2(t^2 + 4t + 2)\,c]/[2(2 + t)]$.
The coefficient of $b$ and the coefficient of $c$ in the limit are the benefit coefficient and the cost coefficient shown in \cref{fig:mechanism}d and e.

\clearpage
\section{Lean statements}\label{sec:lean}
\sloppy
We checked the formal statements of the main text and of the SI with the Lean~4 proof assistant, version \texttt{4.36.0-rc2}, and the \texttt{Mathlib} library.
The Lean files are in the folder \texttt{lean} of the code repository.
\begin{itemize}\raggedright
\item \texttt{MixedStar/Defs.lean}, \texttt{MixedStar/DefsExtra.lean}, and \texttt{MixedStar/DefsGames.lean} define the polynomials of the closed forms. The scripts \texttt{lean/checks/gen\_defs.py}, \texttt{lean/checks/gen\_defs\_extra.py}, and \texttt{lean/checks/gen\_defs\_games.py} write the three files from the symbolic derivation, so no polynomial is copied by hand.
\item \texttt{MixedStar/Signs.lean} proves \cref{thm:dB,thm:Bd} of the main text, \cref{thm:exactunif,lem:Cposunif,cor:minNuni}, and the statements of \cref{thm:exact,cor:minN} for the hub and for a leaf compared with neutral, for the closed forms.
\item \texttt{MixedStar/Chain.lean} defines the transition probabilities of the chain for the donation game and proves the equality of the derivatives of the fixation probabilities at $w = 0$ with the closed forms.
\item \texttt{MixedStar/Defector.lean} proves \cref{cor:dBnever,thm:antisym} of the main text, the comparison with a defector in \cref{cor:minNuni}, the statements of \cref{thm:exact,cor:minN} for a leaf compared with a defector, and \cref{thm:hubK2}.
\item \texttt{MixedStar/LargeN.lean} proves \cref{thm:scaling,cor:unif,cor:window} and \cref{eq:mechratio} of the main text, \cref{thm:largeother}, and the limits of the exact chain behind \cref{prop:mechanism,lem:exposures}.
\item \texttt{MixedStar/ChainGames.lean} defines the transition probabilities of the chain for a general two strategy game and proves the equality of the derivatives of the fixation probabilities at $w = 0$ with the closed forms for games.
\item \texttt{MixedStar/Games.lean} proves \cref{thm:games} of the main text and \cref{thm:gamesdB,cor:gamesdBsign}.
\item \texttt{MixedStar/Audit.lean} prints the axioms of the headline theorems.
\end{itemize}
The headline theorems depend only on the standard axioms \texttt{propext}, \texttt{Classical.choice}, and \texttt{Quot.sound} of Lean.

The fixation probabilities enter the Lean proofs as hypotheses, through the first-step equations of the chain (structures \texttt{FirstStep} and \texttt{FirstStepG}).
The true fixation probabilities satisfy the first-step equations by the first step analysis of \cref{app:derivation}.
The Lean proofs also assume differentiability of the fixation probabilities in $w$ at $w = 0$.
The true fixation probabilities are differentiable at $w = 0$ as the solution of a linear system with coefficients rational in $w$ and with an invertible matrix at $w = 0$.
The probability space of the chain is not constructed in Lean.
The limit process of \cref{app:mechanism} is not constructed in Lean either, so \cref{prop:mechanism} and the values of $K_b$, $K_h$, and $K_l$ in \cref{lem:exposures} are not formalized.
Lean checks three consequences instead.
The exact neutral fixation probability from the hub converges to $1/(2 + t)$.
The exact slope at the hub converges to the right side of \cref{eq:mechgeneral} evaluated with the expected integrals from the hub.
$N$ times the exact slope under uniform initialization converges to $[b\,t\,K_b - c(t\,K_h + (1 + t)K_l)]/(2 + t)$ evaluated with the values of \cref{lem:exposures}, as $n \to \infty$ at fixed $t$.
\Cref{cor:minratio} is not formalized, because the lower bound on the critical ratio over all $\delta$ needs an estimate uniform in $t$.

Each proof about the chain has three ingredients.
First, the derivatives at $w = 0$ of the branch probabilities follow from the transition probabilities by the quotient rule.
Second, the differentiated first-step equations with the boundary values $x_n = 0$ and $y_0 = 0$ have at most one solution (\texttt{homog\_zero}).
Third, the closed forms satisfy the differentiated first-step equations, checked by the tactic \texttt{ring}.
Uniqueness then transfers the closed forms to every solution of the first-step equations.
The positivity of each cost coefficient on $0 \leq \varepsilon \leq 1$ rests on a Bernstein certificate.
With $n = m + 2$, every Bernstein coefficient of the cost coefficient is a polynomial in $m$ with nonnegative coefficients.
The large $N$ statements write each coefficient at $\varepsilon = t/n$ as a power of $n$ times a polynomial in $t$ and $u \coloneqq 1/n$, and take the limit $u \to 0$ by continuity.
In the Lean files \texttt{d} is $\delta$, \texttt{e} is $\varepsilon = 1 - \delta$, \texttt{AUnif n e} and \texttt{CUnif n e} are the polynomials $U$ and $V$ of \cref{eq:Aunif,eq:Cunif}, \texttt{AHub n e} and \texttt{CHub n e} are the polynomials $U_{\mathrm{hub}}$ and $V_{\mathrm{hub}}$ of \cref{eq:Ahub,eq:Chub}, \texttt{ALeaf n e} and \texttt{CLeaf n e} are $U_{\mathrm{leaf}}$ and $V_{\mathrm{leaf}}$, \texttt{A2Leaf n e} and \texttt{C2Leaf n e} are half of $U_{\mathrm{leaf}} + \tilde U_{\mathrm{leaf}}$ and half of $V_{\mathrm{leaf}} + \tilde V_{\mathrm{leaf}}$, and \texttt{hC i w} and \texttt{hD i w} are the fixation probabilities of cooperators from the states $(C, i)$ and $(D, i)$ at selection strength $w$.

\clearpage
\subsection{Overview of the formal results}\label{sec:overview}
The table provides the Lean status and the Lean files of every formal statement of the main text and of the SI.

{\footnotesize
\renewcommand{\arraystretch}{1.05}
\begin{xltabular}{\textwidth}{@{}>{\raggedright\arraybackslash}p{3.3cm}>{\raggedright\arraybackslash}X>{\raggedright\arraybackslash}X>{\raggedright\arraybackslash}p{3.0cm}@{}}
\toprule
\textbf{Statement} & \textbf{Summary} & \textbf{Proof ingredients} & \textbf{Lean} \\
\midrule
\endfirsthead
\toprule
\textbf{Statement} & \textbf{Summary} & \textbf{Proof ingredients} & \textbf{Lean} \\
\midrule
\endhead
\Cref{thm:dB} (main text), Pure dB updating is blind to the benefit &
At $\delta = 1$ the slope at the hub equals $-c(n-1)/[4(n+1)]$, and the slope at a leaf equals $-3c(n-1)/[4n(n+1)]$. &
Closed forms of \cref{app:slopes} at $\delta = 1$. &
Checked (\texttt{Signs.lean}, \texttt{Chain.lean}) \\
\Cref{cor:dBnever} (main text), Pure dB updating never favors a cooperator &
At $\delta = 1$ and $c > 0$ the slopes of $\fix_C$ and of $\fix_C - \fix_D$ are negative for every $b$ and every start. &
\Cref{thm:dB} and the slopes of $\fix_D$ at $\delta = 1$. &
Checked (\texttt{Signs.lean}, \texttt{Defector.lean}) \\
\Cref{thm:Bd} (main text), A larger benefit hurts under pure Bd updating &
At $\delta = 0$ and $b, c > 0$ the slope is negative and strictly decreasing in $b$ for every start. &
Closed forms at $\delta = 0$. &
Checked (\texttt{Signs.lean}, \texttt{Chain.lean}) \\
\Cref{thm:antisym} (main text), Under uniform initialization the two comparisons agree &
Under uniform initialization the slope of $\fix_C + \fix_D$ equals 0, and the slope of $\fix_C - \fix_D$ equals twice the slope of $\fix_C$. &
A polynomial identity in $n$, $\delta$, $b$, and $c$. &
Checked (\texttt{Defector.lean}) \\
\Cref{thm:scaling} (main text), Scaling law of the critical ratio &
Under uniform initialization at fixed $t > 0$, $V/U = 2t + 8 + 4/t + (3t^2 + 13t + 37 + 20/t)/n + O(1/n^2)$. &
$U$ and $V$ equal $n^3$ times polynomials in $t$ and $1/n$. &
Checked (\texttt{LargeN.lean}) \\
\Cref{cor:minratio} (main text), Smallest critical ratio &
Under uniform initialization the minimum of $(b/c)^*$ over all $\delta$ equals $8 + 4\sqrt{2} + (43 + 23\sqrt{2})/n + O(1/n^2)$. &
\Cref{thm:scaling} at $t = \sqrt{2}$ and a lower bound uniform in $t$. &
Not formalized \\
\Cref{cor:unif} (main text), Leading-order rule under uniform initialization &
For $b/c$ above $2t + 8 + 4/t$ the slopes of $\fix_C$ and of $\fix_C - \fix_D$ are positive for every large $n$, and for $b/c$ below the bound the slopes are negative for every large $n$. The bound has minimum $8 + 4\sqrt{2}$ at $t = \sqrt{2}$. &
Limits of the scaled $U$ and $V$ as $n \to \infty$, and \cref{thm:antisym}. &
Checked (\texttt{LargeN.lean}) \\
\Cref{cor:window} (main text), Cooperation window in $\delta$ &
For $r > 8 + 4\sqrt{2}$ and $t > 0$, $2t + 8 + 4/t < r$ holds if and only if $t_- < t < t_+$, and $t_- t_+ = 2$. &
A quadratic inequality in $t$. &
Checked (\texttt{LargeN.lean}) \\
\Cref{prop:mechanism} (main text), Selection through the exposures &
Under uniform initialization, $N$ times the slope in the limit process equals $[b\,t K_b - c(t K_h + (1+t)K_l)]/(2+t)$. &
The limit process of \cref{app:mechanism}, averaged over the uniform start. &
Not formalized. The limit of $N$ times the exact slope agrees (\texttt{LargeN.lean}) \\
\Cref{lem:exposures} (main text), Values of the exposures &
Under uniform initialization $\fix^0 = 1/N$, and the exposures converge to $K_b = 1/2$, $K_h = (3+t)/2$, and $K_l = (4+t)/2$. &
Total changes of $x$, $x^2$, and $Hx$ along the limit process. &
Not formalized \\
\Cref{eq:mechratio} (main text), Critical ratio from the exposures &
$(b/c)^* = K_h/K_b + (1+t)K_l/(tK_b) = 2t + 8 + 4/t$. &
Algebra from \cref{prop:mechanism,lem:exposures}. &
Checked given \cref{prop:mechanism,lem:exposures} (\texttt{LargeN.lean}) \\
\Cref{thm:games} (main text), Two strategy games on a large star &
Under uniform initialization at fixed $t \geq 0$ the slope has the sign of the left side of \cref{eq:games} for every large $n$. &
The chain for games with cubic closed forms, and limits of the scaled polynomials. &
Checked (\texttt{Games.lean}) \\
\Cref{thm:exactunif}, Exact condition under uniform initialization, p.~\pageref{thm:exactunif} &
Under uniform initialization the slope is positive if and only if $bU > cV$. &
The closed form has a positive denominator. &
Checked (\texttt{Signs.lean}) \\
\Cref{lem:Cposunif}, Positivity of the cost coefficient under uniform initialization, p.~\pageref{lem:Cposunif} &
$V > 0$ for $n \geq 2$ and $0 \leq \varepsilon \leq 1$. &
Bernstein certificate in $\varepsilon$. &
Checked (\texttt{Signs.lean}) \\
\Cref{cor:minNuni}, Smallest star under uniform initialization, p.~\pageref{cor:minNuni} &
A positive slope in either comparison requires $n^2 - 6n + 1 > 0$. &
Factorization of $U$, and \cref{thm:antisym}. &
Checked (\texttt{Signs.lean}, \texttt{Defector.lean}) \\
\Cref{thm:exact}, Exact conditions for a start at the hub or at a leaf, p.~\pageref{thm:exact} &
At the hub, at a leaf, and at a leaf compared with a defector, the cost coefficient is positive. The slope is positive if and only if $b$ times the benefit coefficient exceeds $c$ times the cost coefficient. &
Positive denominators, and Bernstein certificates in $\varepsilon$. &
Checked (\texttt{Signs.lean}, \texttt{Defector.lean}) \\
\Cref{cor:minN}, Smallest stars for a start at the hub or at a leaf, p.~\pageref{cor:minN} &
A positive slope requires $n^2 - 4n - 1 > 0$ at the hub, $n^2 - 4n + 1 > 0$ at a leaf compared with a defector, and $n^2 - 8n + 3 > 0$ at a leaf compared with neutral. &
Factorizations of the benefit coefficients, and the sign of a quadratic in $\varepsilon$ for $n \leq 7$. &
Checked (\texttt{Signs.lean}, \texttt{Defector.lean}) \\
\Cref{thm:largeother}, Critical ratios at the hub and at a leaf of a large star, p.~\pageref{thm:largeother} &
At fixed $t > 0$ the critical ratios converge to $2t + 6 + 2/t$ at the hub, $2t + 8 + 6/t$ at a leaf, and $2t + 6 + 3/t$ at a leaf compared with a defector. &
The coefficients equal powers of $n$ times polynomials in $t$ and $1/n$. &
Checked (\texttt{LargeN.lean}) \\
\Cref{thm:hubK2}, A cooperator at the hub is never favored over a defector, p.~\pageref{thm:hubK2} &
For $b \geq 0$, $c > 0$, and $0 \leq \delta \leq 1$ the slope of $\fix_C^{\mathrm{hub}} - \fix_D^{\mathrm{hub}}$ is negative. &
The slope equals $[2bn^2(1-\delta) + cE]/\{(n+1)[\delta(n-1)^2 - (n^2+1)]\}$ with $E \geq n(n-1)$. &
Checked (\texttt{Defector.lean}) \\
\Cref{thm:gamesdB}, Pure dB updating depends only on $R - T$ and $S - P$, p.~\pageref{thm:gamesdB} &
At $\delta = 1$ every slope equals $\alpha(R - T) + \beta(S - P)$ with $\alpha > 0$ and $\beta > 0$. &
Closed forms for games at $\delta = 1$. &
Checked (\texttt{Games.lean}) \\
\Cref{cor:gamesdBsign}, When pure dB updating favors a cooperator, p.~\pageref{cor:gamesdBsign} &
At $\delta = 1$ a cooperator is favored when $R > T$ and $S > P$, and disfavored when $R < T$ and $S < P$. &
\Cref{thm:gamesdB}. &
Checked (\texttt{Games.lean}) \\
\bottomrule
\end{xltabular}
}

\clearpage

\begin{thebibliography}{27}
\providecommand{\natexlab}[1]{#1}
\providecommand{\url}[1]{\texttt{#1}}
\expandafter\ifx\csname urlstyle\endcsname\relax
  \providecommand{\doi}[1]{doi: #1}\else
  \providecommand{\doi}{doi: \begingroup \urlstyle{rm}\Url}\fi

\bibitem[Nowak(2006{\natexlab{a}})]{nowak2006evolutionary}
Martin~A Nowak.
\newblock \emph{Evolutionary Dynamics: Exploring the Equations of Life}.
\newblock Harvard University Press, 2006{\natexlab{a}}.

\bibitem[Nowak(2006{\natexlab{b}})]{nowak2006five}
Martin~A Nowak.
\newblock Five rules for the evolution of cooperation.
\newblock \emph{Science}, 314\penalty0 (5805):\penalty0 1560--1563,
  2006{\natexlab{b}}.

\bibitem[Ohtsuki et~al.(2006)Ohtsuki, Hauert, Lieberman, and
  Nowak]{ohtsuki2006simple}
Hisashi Ohtsuki, Christoph Hauert, Erez Lieberman, and Martin~A. Nowak.
\newblock A simple rule for the evolution of cooperation on graphs and social
  networks.
\newblock \emph{Nature}, 441\penalty0 (7092):\penalty0 502--505, 2006.
\newblock \doi{10.1038/nature04605}.

\bibitem[Allen et~al.(2017)Allen, Lippner, Chen, Fotouhi, Momeni, Yau, and
  Nowak]{allen2017evolutionary}
Benjamin Allen, Gabor Lippner, Yu-Ting Chen, Babak Fotouhi, Naghmeh Momeni,
  Shing-Tung Yau, and Martin~A. Nowak.
\newblock Evolutionary dynamics on any population structure.
\newblock \emph{Nature}, 544:\penalty0 227--230, 2017.
\newblock \doi{10.1038/nature21723}.

\bibitem[Lieberman et~al.(2005)Lieberman, Hauert, and
  Nowak]{lieberman2005evolutionary}
Erez Lieberman, Christoph Hauert, and Martin~A Nowak.
\newblock Evolutionary dynamics on graphs.
\newblock \emph{Nature}, 433\penalty0 (7023):\penalty0 312--316, 2005.

\bibitem[Hindersin and Traulsen(2015)]{hindersin2015most}
Laura Hindersin and Arne Traulsen.
\newblock Most undirected random graphs are amplifiers of selection for
  birth-death dynamics, but suppressors of selection for death-birth dynamics.
\newblock \emph{PLoS computational biology}, 11\penalty0 (11):\penalty0
  e1004437, 2015.

\bibitem[Adlam et~al.(2015)Adlam, Chatterjee, and Nowak]{adlam2015amplifiers}
Ben Adlam, Krishnendu Chatterjee, and Martin~A Nowak.
\newblock Amplifiers of selection.
\newblock \emph{Proceedings of the Royal Society A: Mathematical, Physical and
  Engineering Sciences}, 471\penalty0 (2181):\penalty0 20150114, 2015.

\bibitem[Tkadlec et~al.(2020)Tkadlec, Pavlogiannis, Chatterjee, and
  Nowak]{tkadlec2020limits}
Josef Tkadlec, Andreas Pavlogiannis, Krishnendu Chatterjee, and Martin~A Nowak.
\newblock Limits on amplifiers of natural selection under death-birth updating.
\newblock \emph{PLoS computational biology}, 16\penalty0 (1):\penalty0
  e1007494, 2020.

\bibitem[Brewster et~al.(2024)Brewster, Nowak, and
  Tkadlec]{brewster2024fixation}
David~A. Brewster, Martin~A. Nowak, and Josef Tkadlec.
\newblock Fixation times on directed graphs.
\newblock \emph{PLOS Computational Biology}, 20\penalty0 (7):\penalty0
  e1012299, 2024.
\newblock \doi{10.1371/journal.pcbi.1012299}.

\bibitem[Ohtsuki and Nowak(2006)]{ohtsuki2006evolutionary}
Hisashi Ohtsuki and Martin~A Nowak.
\newblock Evolutionary games on cycles.
\newblock \emph{Proceedings of the Royal Society B: Biological Sciences},
  273\penalty0 (1598):\penalty0 2249--2256, 2006.

\bibitem[Allen et~al.(2019)Allen, Lippner, and Nowak]{allen2019evolutionary}
Benjamin Allen, Gabor Lippner, and Martin~A. Nowak.
\newblock Evolutionary games on isothermal graphs.
\newblock \emph{Nature Communications}, 10:\penalty0 5107, 2019.
\newblock \doi{10.1038/s41467-019-13006-7}.

\bibitem[Allen et~al.(2021)Allen, Sample, Steinhagen, Shapiro, King, Hedspeth,
  and Goncalves]{allen2021fixation}
Benjamin Allen, Christine Sample, Patricia Steinhagen, Julia Shapiro, Matthew
  King, Timothy Hedspeth, and Megan Goncalves.
\newblock Fixation probabilities in graph-structured populations under weak
  selection.
\newblock \emph{PLoS computational biology}, 17\penalty0 (2):\penalty0
  e1008695, 2021.

\bibitem[Kaveh et~al.(2015)Kaveh, Komarova, and Kohandel]{kaveh2015duality}
Kamran Kaveh, Natalia~L Komarova, and Mohammad Kohandel.
\newblock The duality of spatial death--birth and birth--death processes and
  limitations of the isothermal theorem.
\newblock \emph{Royal Society open science}, 2\penalty0 (4):\penalty0 140465,
  2015.

\bibitem[Yagoobi et~al.(2023)Yagoobi, Sharma, and
  Traulsen]{yagoobi2023categorizing}
Sedigheh Yagoobi, Nikhil Sharma, and Arne Traulsen.
\newblock Categorizing update mechanisms for graph-structured metapopulations.
\newblock \emph{Journal of the Royal Society Interface}, 20\penalty0
  (200):\penalty0 20220769, 2023.

\bibitem[Chen et~al.(2016)Chen, McAvoy, and Nowak]{chen2016fixation}
Yu-Ting Chen, Alex McAvoy, and Martin~A. Nowak.
\newblock Fixation probabilities for any configuration of two strategies on
  regular graphs.
\newblock \emph{Scientific Reports}, 6:\penalty0 39181, 2016.
\newblock \doi{10.1038/srep39181}.

\bibitem[Dew and Overton(2025)]{dew2025understanding}
Max Dew and Christopher~E. Overton.
\newblock Understanding the rift between update rules in evolutionary graph
  theory: The intrinsic death rate drives star graphs from amplifying to
  suppressing natural selection.
\newblock \emph{arXiv preprint arXiv:2506.15528}, 2025.
\newblock \doi{10.48550/arXiv.2506.15528}.

\bibitem[Antal et~al.(2006)Antal, Redner, and Sood]{antal2006evolutionary}
Tibor Antal, Sidney Redner, and Vishal Sood.
\newblock Evolutionary dynamics on degree-heterogeneous graphs.
\newblock \emph{Physical Review Letters}, 96\penalty0 (18):\penalty0 188104,
  2006.
\newblock \doi{10.1103/PhysRevLett.96.188104}.

\bibitem[Sood et~al.(2008)Sood, Antal, and Redner]{sood2008voter}
V.~Sood, Tibor Antal, and S.~Redner.
\newblock Voter models on heterogeneous networks.
\newblock \emph{Physical Review E}, 77\penalty0 (4):\penalty0 041121, 2008.
\newblock \doi{10.1103/PhysRevE.77.041121}.

\bibitem[Zukewich et~al.(2013)Zukewich, Kurella, Doebeli, and
  Hauert]{zukewich2013consolidating}
Joshua Zukewich, Venu Kurella, Michael Doebeli, and Christoph Hauert.
\newblock Consolidating birth-death and death-birth processes in structured
  populations.
\newblock \emph{PLoS ONE}, 8\penalty0 (1):\penalty0 e54639, 2013.
\newblock \doi{10.1371/journal.pone.0054639}.

\bibitem[Brewster et~al.(2026)Brewster, Huang, Mitzenmacher, and
  Nowak]{brewster2025mixedjournal}
David~A. Brewster, Yichen Huang, Michael Mitzenmacher, and Martin~A. Nowak.
\newblock Mixed updating in structured populations.
\newblock \emph{PLOS Computational Biology}, 22\penalty0 (9):\penalty0
  e1014829, 2026.
\newblock \doi{10.1371/journal.pcbi.1014829}.

\bibitem[Fotouhi et~al.(2018)Fotouhi, Momeni, Allen, and
  Nowak]{fotouhi2018conjoining}
Babak Fotouhi, Naghmeh Momeni, Benjamin Allen, and Martin~A. Nowak.
\newblock Conjoining uncooperative societies facilitates evolution of
  cooperation.
\newblock \emph{Nature Human Behaviour}, 2:\penalty0 492--499, 2018.
\newblock \doi{10.1038/s41562-018-0368-6}.

\bibitem[Broom and Rycht{\'a}{\v r}(2008)]{broom2008analysis}
Mark Broom and Jan Rycht{\'a}{\v r}.
\newblock An analysis of the fixation probability of a mutant on special
  classes of non-directed graphs.
\newblock \emph{Proceedings of the Royal Society A: Mathematical, Physical and
  Engineering Sciences}, 464\penalty0 (2098):\penalty0 2609--2627, 2008.
\newblock \doi{10.1098/rspa.2008.0058}.

\bibitem[Broom et~al.(2010)Broom, Hadjichrysanthou, and Rycht{\'a}{\v
  r}]{broom2010evolutionary}
Mark Broom, Christoforos Hadjichrysanthou, and Jan Rycht{\'a}{\v r}.
\newblock Evolutionary games on graphs and the speed of the evolutionary
  process.
\newblock \emph{Proceedings of the Royal Society A: Mathematical, Physical and
  Engineering Sciences}, 466\penalty0 (2117):\penalty0 1327--1346, 2010.
\newblock \doi{10.1098/rspa.2009.0487}.

\bibitem[Hadjichrysanthou et~al.(2011)Hadjichrysanthou, Broom, and
  Rycht{\'a}{\v{r}}]{hadjichrysanthou2011evolutionary}
Christoforos Hadjichrysanthou, Mark Broom, and Jan Rycht{\'a}{\v{r}}.
\newblock Evolutionary games on star graphs under various updating rules.
\newblock \emph{Dynamic Games and Applications}, 1\penalty0 (3):\penalty0
  386--407, 2011.
\newblock \doi{10.1007/s13235-011-0022-7}.

\bibitem[de~Souza and Neves(2020)]{desouza2020fixation}
Evandro~P. de~Souza and Armando G.~M. Neves.
\newblock Exact fixation probabilities for the {B}irth-{D}eath and
  {D}eath-{B}irth frequency-dependent {M}oran processes on the star graph.
\newblock \emph{arXiv preprint arXiv:2003.05462}, 2020.

\bibitem[Santos and Pacheco(2005)]{santos2005scale}
F.~C. Santos and J.~M. Pacheco.
\newblock Scale-free networks provide a unifying framework for the emergence of
  cooperation.
\newblock \emph{Physical Review Letters}, 95\penalty0 (9):\penalty0 098104,
  2005.
\newblock \doi{10.1103/PhysRevLett.95.098104}.

\bibitem[Maciejewski et~al.(2014)Maciejewski, Fu, and
  Hauert]{maciejewski2014evolutionary}
Wes Maciejewski, Feng Fu, and Christoph Hauert.
\newblock Evolutionary game dynamics in populations with heterogenous
  structures.
\newblock \emph{PLoS Computational Biology}, 10\penalty0 (4):\penalty0
  e1003567, 2014.
\newblock \doi{10.1371/journal.pcbi.1003567}.

\end{thebibliography}
\end{document}